\documentclass{article}
\usepackage[margin = 2cm]{geometry}
\usepackage{amsmath, amssymb, tikz-cd, amsthm, comment, url}
\usepackage[section]{placeins}
\usepackage{hyperref}

\newtheoremstyle{Normal}{}{}{}{}{\bfseries}{:}{.5em}{}
\theoremstyle{Normal}

\newtheorem{theorem}{Theorem}
\newtheorem{prop}[theorem]{Proposition}
\newtheorem{cor}[theorem]{Corollary}

\newtheorem{ex}[theorem]{Example}
\newtheorem{lemma}[theorem]{Lemma}

\newtheorem{definition}[theorem]{Definition}

\newtheoremstyle{Claim}{1pt}{1pt}{}{\parindent}{\bfseries}{:}{.5em}{}
\theoremstyle{Claim}

\newcommand{\norm}[1]{\left\lVert#1\right\rVert}

\newcommand{\supp}{\operatorname{supp}}

\newcommand{\EE}{\mathbb E}

\newcommand{\PP}{\mathbb P}
\newcommand{\RR}{\mathbb R}
\newcommand{\QQ}{\mathbb Q}
\newcommand{\ZZ}{\mathbb Z}

\title{Stability and instability conditions for asymptotically linear stochastic reaction networks with bounded nonlinearity}
\author{Daniele Cappelletti and Aidan Howells}

\begin{document}

\maketitle

\begin{abstract}
    Certifying positive recurrence or transience for stochastic models of chemical reaction networks has been an active area of research in the last decades, with impact on biochemical applications. In biochemistry, often the chemical species can be classified as either bounded or unbounded. In this setting, we explicitly construct Foster-Lyapunov functions for positive recurrence and transience under sufficient linear conditions. More specifically, we require that reactions that do not have an asymptotically linear contribution to the drift of unbounded species satisfy another explicit constraint. Lastly, we design an algorithm to check our conditions via linear programming techniques and apply it to large repositories of real-world biochemical models.
\end{abstract}

\section{Introduction}

The mathematical study of systems of chemical reactions has a long history, and its modern form dates back to \cite{Horn_Jackson_1972, Kurtz_1972}. There are many mathematical models one can build for such systems, but the most common are deterministic mass-action kinetics, and stochastic mass-action kinetics \cite{erdi1989mathematical, Anderson_Kurtz_2015}. In both cases, one of the most important questions is determining whether the system is \emph{stable}. There is a zoo of stability notions, for example from putting various conditions on the speed and radius of convergence, but for the purposes of this introduction we will say that the deterministic models are stable when they are locally converging to some steady state, and the stochastic models are stable when their probability distribution is converging to a stationary distribution.

Stability of these models is a hard problem in general, and is known only in some cases, such as that of the deficiency zero theorem, which was proven in the 1970s for deterministic mass-action models \cite{Horn_Jackson_1972, Horn_1972, Feinberg_1972} and from 2010 to 2018 for stochastic mass-action models \cite{Anderson_Craciun_Kurtz_2010, Anderson_Cappelletti_Koyama_Kurtz_2018}. Most relevantly for this paper, one special case where stability is known is the case where no reactions involve multiple chemical species combining, and instead are either inflows or monomolecular reactions. In that case, the deterministic mass-action model takes the form $\dot x=Mx+b$ for some matrix $M$, and stability is assured whenever all eigenvalues of $M$ have negative real part by classical theory. In the stochastic setting, the same holds, as proven in \cite{Gupta_Briat_Khammash_2014}. In the latter, bimolecular reactions are allowed provided that their total contribution to the drift of a positive linear function of the state is non-positive, which in particular excludes all networks with a non-negative conservation law (see Section~\ref{sec:related work} below). This limits the applicability of the result to real-world models, where reactions with multiple inputs and conserved quantities, such as the total amount of an enzyme, are common.

The first aim of our paper, which focuses on stochastic models of reaction networks, is to extend the result above to include certain reactions with multiple input species, where some of the inputs are present in bounded quantities.

The stability result for networks with only inflows and monomolecular reactions also has a parallel for instability. Namely, it is known that such models are unstable when the matrix $M$ has at least one eigenvalue with positive real part. This is classical for the deterministic models, and for the stochastic models see \cite[Corollary 20]{Cappelletti_Howells_Xu_2026}, or see \cite[Chapter V]{AN04} for a similar result in the context of multi-type branching processes. We have an analogous result in our setting. 

We classify the chemical species into bounded and unbounded, and we require that a set of reactions changes the unbounded species at an asymptotically linear rate. The other reactions either have a bounded rate when the counts of the bounded species are fixed, or are required not to increase a certain linear function of the state, with no assumption on their rates. Our result on positive recurrence requires no specific form of the reaction rates, while the one on transience assumes that the reactions changing the unbounded species at an asymptotically linear rate are monomolecular with mass-action kinetics. Moreover, we show that once the bounded species and the classes of reactions are chosen, checking the hypotheses of our results reduces to solving a linear programming problem. All choices (that is, for the partition of species into bounded and unbounded, and for the division of reactions into classes) could in principle be examined by brute force; instead, the algorithm we provide either accepts a choice given by the user, or automatically finds and considers a single admissible classification, which trades a bit of generality for speed. We apply the algorithm to the models of the BioModels database \cite{BioModels} and of JWS Online \cite{JWS_Online}. Among the $1172$ models with at least one unbounded species, it certifies positive recurrence for some choice of the rate constants in $280$, of which $57$ are mass-action models that the linear programs of \cite{Gupta_Briat_Khammash_2014} cannot certify, and transience in $23$. Conversely, those programs certify $12$ mass-action models that our algorithm does not (see Section~\ref{sec:repositories}).

Our results are stated in terms of \emph{convergence exponentially fast} and of \emph{evanescence}, which are strong notions of stability and instability. On an irreducible state space, a model converges exponentially fast if and only if it is exponentially ergodic, that is, if it converges to its stationary distribution at an exponential rate. On a reducible state space the notion extends exponential ergodicity as follows: the model is exponentially ergodic on every closed communicating class, and it enters one of them in a time with a finite exponential moment (see Definition~\ref{def: converges exponentially fast}). Similarly, evanescence specifies that a model, potentially living in a reducible state space, has a positive probability of drifting towards infinity. Both notions were used in the same sense in \cite{Cappelletti_Howells_Xu_2026}.

A similar but different scenario from the one in the present paper is given in \cite{Cappelletti_Howells_Xu_2026}, where the model switches among finitely many networks with asymptotically linear rates according to an independent Markov chain called the environment. Conditions for stability and instability are given there when the switching is sufficiently fast or sufficiently slow. In \cite{Cappelletti_PalMajumder_Wiuf_2021} the environment is allowed to have infinitely many states, but apart from the inflows, which may produce several molecules at a time, every reaction is assumed to consume a single molecule and to produce at most one, and only structural conditions for positive recurrence are given. The environment can be equivalently expressed by additional species, one for each of its states, with a single molecule present at any time. These species are bounded, and each reaction of the original networks has one of them among its inputs. In \cite{Cappelletti_Howells_Xu_2026}, however, the reactions involving the ``non-environmental species'' cannot change the state of the environment. By contrast in this paper such reactions are allowed to change the bounded species, as occurs, for instance, in Michaelis--Menten enzyme kinetics. That said, our conditions do not depend on the speed of the reactions among the bounded species, and do not recover the results of \cite{Cappelletti_Howells_Xu_2026}.

In the rest of this section, we define the terminology that we will use, and precisely define the setting. In Section~\ref{sec:preliminary}, we state and prove two technical lemmas that will be used in the main proofs. In Section~\ref{sec:positive recurrence}, we state and prove our stability results, and in Section~\ref{sec:transience} we cover the instability results. Section~\ref{sec:examples} consists of examples, including a subsection on applying our result to systems with Michaelis--Menten enzyme kinetics. Lastly, in Section~\ref{sec:LP} we point out the applicability of techniques from linear programming for checking that the hypotheses of our theorems are satisfied, and provide explicit algorithms that can be used. We then report the results of their application to the BioModels database and to JWS Online, and we compare them with related work.

\subsection{Notation and Terminology}

Given vectors $v,w\in \RR^d$, we write $v\geq 0$ or $v\geq w$ if the inequalities hold component-wise. We denote by $\RR^d_{>0}, \RR^d_{\geq 0}, \ZZ^d_{>0},$ and $\ZZ^d_{\geq 0}$ the sets of positive reals, non-negative reals, positive integers, and non-negative integers, respectively.

We assume general knowledge of continuous time Markov chains (CTMCs) \cite{Norris_1997}.

 Let $\mathcal S$ be any finite set; we refer to the elements of $\mathcal S$ as \emph{species}. Linear combinations of species with coefficients in $\ZZ_{\ge0}$ are called \emph{complexes}. Suppose we have a finite set $\mathcal R$ of \emph{reactions}, each of which is an arrow from one complex (called the \emph{source complex}) to a second complex (called the \emph{product complex}). A \emph{chemical reaction network} (CRN) is a pair $(\mathcal S,\mathcal R)$ where $\mathcal S$ and $\mathcal R$ are as discussed. CRNs are frequently drawn as a directed graph whose vertices are the complexes appearing in at least one reaction and whose edges are the reactions. While strictly speaking complexes are linear combinations over $\ZZ_{\ge0}$ of species, it is standard to view them as elements of $\ZZ_{\ge0}^{\mathcal S}$ by identifying linear combinations with their coefficients, and is even more common to abuse notation further by implicitly fixing an ordering of the species and viewing complexes as elements of $\ZZ_{\ge0}^d$ for $d\in\ZZ_{>0}$ the number of species. We will say that a reaction $y\to y'\in\mathcal R$ is \emph{monomolecular} if the vector $y\in\ZZ_{\ge0}^d$ has exactly one entry which is one and all other entries are zero. A reaction $y\to y'\in\mathcal R$ is an \emph{inflow} if $y=0$.

Given a CRN $(\mathcal S,\mathcal R)$, if $w\in\RR^{\mathcal S}$ is a vector assigning values to each species, then the value $w$ assigns to a reaction $y\to y'\in\mathcal R$ is given by $(y'-y)\cdot w$. 

To each reaction $y\to y'\in\mathcal R$, assign a function, termed \emph{rate function}, $\lambda_{y\to y'}\colon \ZZ_{\ge0}^d\to\RR_{\geq 0}$. We consider a CTMC with state space $\ZZ_{\ge0}^d$ such that for each $v\in \ZZ^d$, the Markov chain can transition from state $x\in\ZZ_{\ge0}^d$ to state $x+v\in\ZZ_{\ge0}^d$ with transition rate
\[
\mathop{\sum_{y\to y'\in \mathcal R}}\limits_{y'-y=v}\lambda_{y\to y'}(x).
\]
We assume throughout that $\lambda_{y\to y'}(x)=0$ unless $x\ge y$, that is, a reaction can only occur when the molecules of its source complex are available.

A popular choice of kinetics is that of \emph{mass-action kinetics}: to each reaction $y\to y'\in\mathcal R$, assign a number, or \emph{rate constant}, $\kappa_{y\to y'}\in\RR_{>0}$, and define the rate functions as
$\lambda_{y\to y'}(x):=\kappa_{y\to y'}\prod_{m=1}^d\prod_{j=0}^{y_m-1}(x_m-j)$. Put another way, if the state space $x\in\ZZ_{\ge0}^d$ is interpreted as a vector listing the number of each species, then the rate of reaction $y\to y'$ is directly proportional to the number of ways to select the input species $y$ from the available species $x$, with constant of proportionality $\kappa_{y\to y'}$.

A CTMC with unique stationary distribution $\pi$ is said to be \emph{exponentially ergodic} if there exists a constant $\eta>0$ and a function $f$ such that
\[
\norm{P_t(x,\cdot)-\pi(\cdot)}_{\mathrm{TV}}\le f(x) e^{-\eta t},
\]
for all $x$ and all $t$, where $P_t(x,\cdot)$ is the distribution at time $t$ of the chain started at $x$ and $\norm{\cdot}_{\mathrm{TV}}$ is the total variation norm.

The following definition is taken from \cite{Cappelletti_Howells_Xu_2026}, and it is a generalization of exponential ergodicity to CTMCs that are not necessarily irreducible.

\begin{definition}\label{def: converges exponentially fast}
Let $X$ be a CTMC on $\mathbb S\subseteq \ZZ^d$. We say that $X$ \emph{converges exponentially fast} if
\begin{enumerate}
    \item $X$ restricted to any closed communicating class is exponentially ergodic;
    \item there exists $\gamma\in\RR_{>0}$ such that for every $x\in \mathbb S$ we have $\EE_x[e^{\gamma \tau}]<\infty$, where $\tau=\inf\{t\in\RR_{>0}\,:\,X(t)$ is in a closed communicating class$\}$.
\end{enumerate}
\end{definition}

For our purposes, we will need the following refinement:

\begin{definition}
Let $X$ be a CTMC on $\mathbb S\subseteq \ZZ^d$, and let $I\subseteq\{1,\cdots,d\}$. We say that $X$ \emph{converges exponentially fast in $I$} if
\begin{enumerate}
    \item $X$ restricted to any closed communicating class is exponentially ergodic;
    \item for every choice of reals $\{x_i'\}_{i\notin I}$, there exists $\gamma\in\RR_{>0}$ such that for every $x\in \mathbb S$ such that $x_i=x_i'$ for all $i\notin I$, we have $\EE_x[e^{\gamma \tau}]<\infty$, where $\tau=\inf\{t\in\RR_{>0}\,:\,X(t)$ is in a closed communicating class$\}$.
\end{enumerate}

If $X$ is the CTMC associated with a CRN $(\mathcal S,\mathcal R)$, we will write that $X$ \emph{converges exponentially fast in $\mathcal S'$} for $\mathcal S'\subseteq\mathcal S$ to mean that $X$ converges exponentially fast in $I$ where $I$ is the set of indexes of species in $\mathcal S'$.
\end{definition}

Notice that in the case where $I=\{1,\cdots,d\}$, the above simplifies to the previous definition, whereas if $I\subsetneq \{1,\cdots,d\}$ then it is in principle weaker.

If $X$ is a non-explosive CTMC on (a subset of) $\RR^d$ and $\norm{X(t)}_{\ell^1}\to\infty$ with positive probability when the process is started in state $x$, then we say $x$ is \emph{evanescent} for the process, consistent with the definition in \cite[Section~3.1, p.526]{Meyn_Tweedie_1993} for Markov processes on a general state space. Like transience and recurrence, evanescence is a class property of a Markov chain. Moreover, evanescence is equivalent to transience for irreducible CTMCs \cite[Section~3.1]{Meyn_Tweedie_1993}. In general, one may think of evanescent states as transient states from which the chain fails to reach a recurrent state with positive probability \cite[Proposition~1]{Cappelletti_Howells_Xu_2026}.

\subsection{Asymptotically Linear with Bounded Nonlinearity Setting}

\newcommand{\ALBN}{\textbf{ALBN}}

Suppose that we have a CRN $(\mathcal S,\mathcal R)$ whose species can be divided into two categories, \emph{unbounded species} $\mathcal S_u$ and \emph{bounded species} $\mathcal S_b$, where $d_u:=|\mathcal S_u|$ and $d_b:=|\mathcal S_b|$. We assume that there is a \emph{subconservation law} for the bounded species, i.e., that there exists a positive vector $w^0\in\RR_{>0}^{d_b}$ such that the value $x\mapsto w^0\cdot x_b$ is not increased by any reaction in $\mathcal R$.

We will denote the generator of this CRN by $\mathcal L$. Given a vector $v\in \ZZ^{d_u+d_b}$, we abuse notation slightly by writing $v=(v_u,v_b)\in\ZZ^{d_u}\times\ZZ^{d_b}$, where the vector $v_u$ gives the projection onto $\ZZ^{d_u}$, and similarly for $v_b$. Let $\mathcal R_b$ be a subset of reactions whose rate functions are bounded over each set $\{x\in\ZZ^{d_u+d_b}_{\ge0}: x_b =x_b'\}$ with fixed $x_b'\in\ZZ^{d_b}_{\ge0}$. Further, suppose that $M\in \RR^{d_u\times d_u}$ is a fixed matrix, and let $\mathcal R_u$ be a subset of $\mathcal R\setminus \mathcal R_b$ satisfying
\begin{equation}\label{eq:asymptotically-linear}
    \sum_{y\to y'\in \mathcal R_u} \lambda_{y\to y'}(x) (y'-y)=(Mx_u,0)+o(\norm{x_u})
\end{equation}
as $\norm{x_u}\to\infty$ with $x_b$ fixed. Finally, let $\mathcal R_m:=\mathcal R\setminus(\mathcal R_u\cup\mathcal R_b)$.

The assumption that there exists a subconservation law for the bounded species implies that for each fixed starting state, there is a bound on the count of each bounded species, hence the name. The terminology ``unbounded species" is on somewhat less firm ground, as our assumptions do technically allow for the possibility that one or more of these species is actually bounded in the sense of the previous sentence.

One more definition will be useful below: that of a strict $\mathcal S_b$-subconservation law. If $C\subseteq\mathcal R$ is a set of reactions, and $z\in\RR_{>0}^{d_b}$ is a vector with the property that $z\cdot (y'-y)_b\le0$ for all $y\to y'\in C$, then we say that $z$ is an \emph{$\mathcal S_b$-subconservation law for $C$}, and if $z\cdot (y'-y)_b<0$ for at least one $y\to y'\in C$ we say that it is \emph{strict}.

\section{Preliminary Results}\label{sec:preliminary}

The main tool used for the proof of our stability and instability results is the Foster-Lyapunov theory as developed in \cite{Meyn_Tweedie_1993}. Specifically, the basic idea for proving our stability result will be to construct a function of the form $f(x)=v\cdot x_u+w\cdot x_b$, such that $\mathcal L f(x)$ is asymptotically negative. In order to prove instability, we will use a function of the form $g(x)=1-(\gamma+f(x))^{-1}$, with $f$ of the same form as for stability, such that $\mathcal{L} g(x)$ is asymptotically non-negative. We will assume a suitable $v$ exists and controls the behavior of the unbounded species. For the arguments to go through, we will need to pick $w$ carefully so that, in the asymptotic analysis, the reactions which involve bounded species cannot overpower the reactions which do not. The following lemma will be used to show that we can indeed pick such a vector $w$, provided that $v$ does not increase along any sequence of reactions that do not change the counts of the bounded species.

\begin{lemma}\label{lem:iff_w_existance}
 Working in the \ALBN{} Setting, let $v\in\RR^{d_u}$. Then, there exists a positive vector $w\in\RR_{>0}^{d_b}$ such that $(v,w)\cdot (y'-y)\leq 0$ for all $y\to y'\in\mathcal{R}_m$ if and only if
 \begin{equation}\label{eq:fghytrfg}
     \sum_{y\to y'\in\mathcal{R}_m} a_{y\to y'} v\cdot (y'-y)_u\leq 0 
 \end{equation}
 for all choices of non-negative integers $a_{y\to y'}$ such that
 \begin{equation}\label{eq:qwertgdsazxcvbnm}
     \sum_{y\to y'\in\mathcal{R}_m} a_{y\to y'} (y'-y)_b=0.
 \end{equation}
\end{lemma}

\begin{proof}
The proof relies on Integer Farkas' Lemma, stated in the appendix as Lemma~\ref{lem:integer farkas}. Let $\Gamma$ be a matrix whose rows are the reaction vectors $y'-y\in \mathcal R_m$. Denote $\Gamma=(\Gamma_u, \Gamma_b)$ where the rows of $\Gamma_u$ are $(y'-y)_u$ and similarly the rows of $\Gamma_b$ are $(y'-y)_b$. Then for any $w\in\RR^{d_b}$, we have $(v,w)\cdot (y'-y)\leq 0$ for all $y\to y'\in\mathcal{R}_m$ if and only if $\Gamma_b w\leq -\Gamma_u v$. Since $\Gamma_b$ is an integer matrix, by Integer Farkas' Lemma such a $w\in\RR^{d_b}$ (not necessarily positive) exists if and only if for every choice of nonnegative integers $a_{y\to y'}$ satisfying \eqref{eq:qwertgdsazxcvbnm} we have \eqref{eq:fghytrfg}.

It remains only to show that $w$ can be taken to be positive without loss of generality. Toward this end, notice that if $(v,w)$ and $(v',w')$ both satisfy the condition that $(v,w)\cdot(y'-y)\le0$, then so does their sum $(v+v',w+w')$ since the dot product distributes over addition. Taking $v'$ to be the zero vector and $w'$ to be a sufficiently large positive multiple of $w^0$ such that $w+w'\in\RR_{>0}^{d_b}$, we see that $(v',w')\cdot(y'-y)$ is a positive constant times $w^0\cdot(y'-y)_b$, which is non-positive for all reactions $y\to y'$ by assumption.
\end{proof}

The following lemma does not provide a characterization for when a certain $w$ exists as in Lemma~\ref{lem:iff_w_existance}, but it only gives a sufficient condition. The nature of this condition is structural and relies on (sub)-conservation laws for the bounded species, and in that differs from the algebraic conditions of Lemma~\ref{lem:iff_w_existance}.

\begin{lemma}\label{lem: existance of w}
    Working in the \ALBN{} Setting, there exists a positive vector $w\in\RR_{>0}^{d_b}$ such that $w\cdot(y'-y)_b\le0$ for every $y\to y'\in\mathcal R_m$, with the further property that $w\cdot(y'-y)_b<0$ whenever every $C\subseteq\mathcal R_m$ containing $y\to y'$ has at least one strict $\mathcal S_b$-subconservation law.
\end{lemma}

\begin{proof}
    We recursively construct a sequence of vectors, starting with $w^0$. To begin, let $i=0$.
    
    Consider the set
    \[
        C_i:=\{y\to y'\in\mathcal R_m:w^i\cdot(y'-y)_b=0\}.
    \]
    If there do not exist any strict $\mathcal S_b$-subconservation laws for $C_i$, let $w=w^i$ and terminate the algorithm. Otherwise, let $z^i\in\RR_{>0}^{d_b}$ be a strict $\mathcal S_b$-subconservation law for $C_i$. In this case, let $w^{i+1}:=\alpha_i w^i+z^i$ for some $\alpha_i>0$ large enough that $w^{i+1}$ is a strict $\mathcal S_b$-subconservation law for $\mathcal R_m$ with the property that $w^{i+1}\cdot (y'-y)_b<0$ both for all $y\to y'\notin C_i$ and also for at least one $y\to y'\in C_i$. To see that it is possible to pick such an $\alpha_i$, note that
    \[
        w^{i+1}\cdot (y'-y)_b=\alpha_i w^i\cdot (y'-y)_b+z^i\cdot (y'-y)_b;
    \]
    for $y\to y'\notin C_i$ the second summand $z^i\cdot (y'-y)_b$ may be positive but the first summand $\alpha_i w^i\cdot (y'-y)_b$ is negative by definition, whereas for $y\to y'\in C_i$ we know that the first summand is zero and the second is non-positive generally and strictly negative for at least one reaction. With $w^{i+1}$ so defined, now increment $i$ and return to the beginning of the recursion (``Consider the set $C_i:=$...").

    First, we claim the construction above eventually halts. Indeed, our choice of $\alpha_i$ precisely guarantees that $C_{i+1}$ is a proper subset of $C_i$; since $\mathcal R_m$ is finite to begin with, we conclude that the algorithm must terminate after finitely many steps.

    Second, we claim that $w$ has the desired properties. Let $i$ be the stage at which the algorithm terminates, so that $w=w^i$. We know that $w^i$ is an $\mathcal S_b$-subconservation law (by assumption if $i=0$, and by construction otherwise), which by definition means that $w\cdot(y'-y)_b\le0$ for every $y\to y'\in\mathcal R_m$. Moreover, assume $y\to y'$ is such that every $C\subseteq\mathcal R_m$ containing $y\to y'$ has at least one strict $\mathcal S_b$-subconservation law. In particular, consider the set $C_i$. Since by assumption the algorithm terminates at stage $i$, it must be that there do not exist any strict $\mathcal S_b$-subconservation laws for $C_i$. But then $y\to y'\notin C_i$ by assumption on $y\to y'$, so we must have $w\cdot(y'-y)_b=w^i\cdot(y'-y)_b<0$ by definition of $C_i$. This verifies that $w$ has all the claimed properties.
\end{proof}

\section{Positive Recurrence}\label{sec:positive recurrence}

\begin{theorem}\label{thm:positive recurrence-alt}
    Working in the \ALBN{} Setting, suppose that there exists a positive vector $v$ such that the vector $vM$ is negative, and suppose that
\begin{equation*}
     \sum_{y\to y'\in\mathcal{R}_m} a_{y\to y'} v\cdot (y'-y)_u\leq 0 
\end{equation*}
for all choices of non-negative integers $a_{y\to y'}$ such that
\begin{equation*}
     \sum_{y\to y'\in\mathcal{R}_m} a_{y\to y'} (y'-y)_b=0.
\end{equation*}
    Then the model is non-explosive and converges exponentially fast in $\mathcal S_u$.
\end{theorem}

\begin{proof}
    Noting that the hypotheses of this theorem were chosen exactly so that Lemma \ref{lem:iff_w_existance} applies, let $w$ be the vector given by the lemma, with the property that $(v,w)\cdot(y'-y)\le 0$ for all $y\to y'\in\mathcal R_m$. Now define $f:\ZZ^{d_u+d_b}_{\ge0}\to\RR$ by $f(x)=v\cdot x_u+w\cdot x_b$. If $\mathcal L$, as always, denotes the generator of the CRN, we have
    \begin{align}\nonumber
        \mathcal Lf(x)
        &=\sum_{y\to y'\in\mathcal R}\lambda_{y\to y'}(x)(f(x+y'-y)-f(x))\\\nonumber
        &\le\sum_{y\to y'\in\mathcal R_u}\lambda_{y\to y'}(x)(f(x+y'-y)-f(x))+\sum_{y\to y'\in\mathcal R_b}\lambda_{y\to y'}(x)(f(x+y'-y)-f(x))\\\nonumber
        &=\sum_{y\to y'\in\mathcal R_u}\lambda_{y\to y'}(x)(v\cdot(y'-y)_u+w\cdot(y'-y)_b)+\sum_{y\to y'\in\mathcal R_b}\lambda_{y\to y'}(x)(v\cdot(y'-y)_u+w\cdot(y'-y)_b)\\\nonumber
        &=(v,w)\cdot(M\cdot x_u,0)+o(\norm{x_u})+\sum_{y\to y'\in\mathcal R_b}\lambda_{y\to y'}(x)(v\cdot(y'-y)_u+w\cdot(y'-y)_b)\\\label{eq:PR-alt upper bound}
        &=(vM)\cdot x_u+o(\norm{x_u})+\sum_{y\to y'\in\mathcal R_b}\lambda_{y\to y'}(x)(v\cdot(y'-y)_u+w\cdot(y'-y)_b);
    \end{align}
    the inequality holds because the contribution to the generator of each reaction in $\mathcal R_m$ is non-positive by choice of $w$.

    To deal with the contribution of the reactions in $\mathcal R_b$, fix a real constant $c>0$ and consider the sublevel set $\Xi_c:=\{x\in\ZZ^{d_u+d_b}_{\ge0}: w^0\cdot x_b\le c\}$. Since $w^0$ is a subconservation law for the bounded species, it follows that the set $\Xi_c$ is closed, in the Markov chain sense that the process cannot leave $\Xi_c$. Moreover, notice that there are only finitely many $x_b'\in\ZZ^{d_b}_{\ge0}$ with $w^0\cdot x_b'\le c$, and hence on $\Xi_c$ the sum over $\mathcal R_b$ in \eqref{eq:PR-alt upper bound} is bounded above by a constant by definition of $\mathcal R_b$.

    Since $(vM)$ is a negative vector by assumption, it follows from the previous paragraph that the upper bound \eqref{eq:PR-alt upper bound} above is asymptotically linear in the vector $x_u$ within $\Xi_c$, with strictly negative leading coefficient.

    Therefore, both Theorems \ref{thm:lyapunov-nonexplosivity} and \ref{thm:Lyapunov-exponential-ergodicity} apply to the restriction of the model to $\Xi_c$ (which is a Markov chain in its own right since $\Xi_c$ is closed), and hence this restriction is non-explosive and converges exponentially fast. Since the union of the $\Xi_c$ is the entire state space, the entire process is non-explosive, and since for each fixed $x_b'$ with $w^0\cdot x_b'\le c$ the set $\Xi_c$ contains all $x$ with $x_b=x_b'$, we see that the whole process converges exponentially fast in $\mathcal S_u$, as claimed.
\end{proof}

\begin{cor}\label{cor:positive recurrence}
    Working in the \ALBN{} Setting, suppose that there exists a positive vector $v$ such that the vector $vM$ is negative, with the further property that for each reaction $y\to y'$ in $\mathcal R_m$ such that $v\cdot (y'-y)_u$ is positive, every $C\subseteq\mathcal R_m$ containing $y\to y'$ has at least one strict $\mathcal S_b$-subconservation law. Then the model is non-explosive and converges exponentially fast in $\mathcal S_u$.
\end{cor}

\begin{proof}
Let $v$ be as given in the statement of the corollary. Suppose that for each $y\to y'\in \mathcal R_m$, we have a corresponding non-negative integer $a_{y\to y'}$, with the (collective) property that
\begin{equation}\label{eq:PR-cor-sum-zero}
    \sum_{y\to y'\in\mathcal{R}_m} a_{y\to y'} (y'-y)_b=0.
\end{equation}
Suppose towards a contradiction that
\begin{equation*}
    \sum_{y\to y'\in\mathcal{R}_m} a_{y\to y'} v\cdot (y'-y)_u > 0.
\end{equation*}
In particular, it must be the case that $v\cdot (\widehat y'-\widehat y)_u > 0$ for some $\widehat y\to \widehat y'$ such that $a_{\widehat y\to \widehat y'}>0$; let $\widehat y\to \widehat y'$ be such. Then by hypothesis every $C\subseteq\mathcal R_m$ containing $\widehat y\to \widehat y'$ has at least one strict $\mathcal S_b$-subconservation law, so by Lemma \ref{lem: existance of w} there is some $w\in\RR^{d_b}_{>0}$ such that $w\cdot (y'-y)_b\le 0$ for all $y\to y'\in\mathcal R_m$, and with $w\cdot (\widehat y'-\widehat y)_b<0$. But consider the dot product of $w$ with the vector $\sum a_{y\to y'} (y'-y)_b$. On the one hand, by choice of $w$ plus the aforementioned fact that $a_{\widehat y\to \widehat y'}>0$, we see that
\begin{align*}
    w\cdot \sum_{y\to y'\in\mathcal{R}_m} a_{y\to y'} (y'-y)_b
    &=\sum_{y\to y'\in\mathcal{R}_m} a_{y\to y'} w\cdot(y'-y)_b\\
    &\le a_{\widehat y\to \widehat y'} w\cdot (\widehat y'-\widehat y)_b\\
    &<0.
\end{align*}
On the other hand, applying equation \eqref{eq:PR-cor-sum-zero} we see that
\begin{align*}
    w\cdot\sum_{y\to y'\in\mathcal{R}_m} a_{y\to y'} (y'-y)_b=w\cdot 0=0.
\end{align*}
This is a contradiction. Since our choice of non-negative integers $a_{y\to y'}$ was arbitrary, subject only to \eqref{eq:PR-cor-sum-zero}, we conclude that for every choice of non-negative integers $a_{y\to y'}$ which satisfy \eqref{eq:PR-cor-sum-zero} we have
\begin{equation*}
     \sum_{y\to y'\in\mathcal{R}_m} a_{y\to y'} v\cdot (y'-y)_u\leq 0.
\end{equation*}
But this means precisely that the hypotheses of Theorem \ref{thm:positive recurrence-alt} are satisfied. The desired result follows.
\end{proof}

\section{Transience}\label{sec:transience}

In some sense, Lemmas \ref{lem: existance of w} and \ref{lem:iff_w_existance} give us conditions for the existence of a linear Lyapunov function. However, Lyapunov functions for transience need to be bounded (see Theorem \ref{thm:Lyapunov-transience} in the Appendix). The following theorem, Theorem \ref{thm:transience}, serves to bridge that gap. Compare Theorems 10 and 16 in \cite{Cappelletti_Howells_Xu_2026}, whose proofs are very similar. In particular, Corollary 20 from that paper (which is a corollary of either theorem) implies that every state $x_u$ with the property that $v\cdot x_u>0$ is evanescent for the CRN $(\mathcal S_u,\mathcal R_u)$; Theorem \ref{thm:transience}, then, can be understood as saying that the addition of the bounded species does not disturb this property other than by causing an explosion, and that when the rates of the added reactions grow at most linearly in the unbounded species, then even the caveat about explosions is unnecessary. Note that the reactions in $\mathcal R_u$ are now assumed to be monomolecular and endowed with mass-action kinetics.

\begin{theorem}\label{thm:transience}
    Working in the \ALBN{} Setting, assume further that each reaction in $\mathcal R_u$ is endowed with mass-action kinetics and is monomolecular. Suppose that there exists a non-zero non-negative vector $v\in\RR_{\ge0}^{d_u}$ such that the vector $vM$ is non-negative, with the property that for each entry in $v$ which is strictly positive, the corresponding entry in $vM$ is also strictly positive. Suppose further that there exists a vector $w\in\RR^{d_b}_{<0}$ such that $(v,w)\cdot(y'-y)\ge0$ for every $y\to y'\in\mathcal R_m$. Then for every $x$ with the property that $v\cdot x_u>0$, either the state $x$ is evanescent, or the process explodes with positive probability when started in state $x$. Moreover, if for every reaction $y\to y'\in\mathcal R_m$ and every $x_b$ there is a constant $C$ such that $\lambda_{y\to y'}(x_u, x_b)\leq C(1+\norm{x_u})$ for every $x_u$, then explosion cannot occur and every such state $x$ is actually evanescent.
\end{theorem}

\begin{proof}
    Under mass-action kinetics, the rate of a monomolecular reaction whose source complex contains no unbounded species is bounded over each set $\{x\in\ZZ^{d_u+d_b}_{\ge0}: x_b=x_b'\}$ with fixed $x_b'\in\ZZ^{d_b}_{\ge0}$, and its contribution to the left-hand side of \eqref{eq:asymptotically-linear} is $o(\norm{x_u})$ for each fixed $x_b$. Hence, moving such reactions from $\mathcal R_u$ to $\mathcal R_b$ changes neither $M$ nor the hypotheses of the theorem, and we may assume that the source complex of every reaction in $\mathcal R_u$ consists of one molecule of an unbounded species. In this case, $y_b=0$ for every $y\to y'\in\mathcal R_u$, and $y'_b=0$ as well, since $w^0\cdot y'_b=w^0\cdot(y'-y)_b\le0$ and $w^0$ is positive.

    Define $f:\ZZ^{d_u+d_b}_{\ge0}\to\RR$ by $f(x)=(v,w)\cdot x=v\cdot x_u+w\cdot x_b$. Notice that since $w$ is negative, the function $f$ can take negative values. However, for each $c>0$ there are  finitely many possible values of $x_b$ on the sublevel set $\Xi_c:=\{x\in\ZZ^{d_u+d_b}_{\ge0}: w^0\cdot x_b\le c\}$, and hence $f$ is at least bounded from below on $\Xi_c$.

    So fix a particular $c>0$ going forward, and pick $\gamma>0$ sufficiently large that $\gamma+f(x)>0$ for all $x\in\Xi_c$, and define $g(x):=1-(\gamma+f(x))^{-1}$. As usual, let $\mathcal L$ denote the generator of the CRN. The proof from here will be divided into two parts. In the first part, we will show that $\mathcal Lg(x)>0$ whenever $x=(x_u,x_b)$ is any state such that $v\cdot x_u$ is sufficiently large (where ``sufficiently large" is relative only to $\Xi_c$). In the second part, we will use the result of the first part to prove transience.
    
    \textbf{Part 1:} Let $\widetilde {\mathcal R}_u$ denote the subset of $\mathcal R_u$ consisting of reactions $y\to y'$ such that $v\cdot y_u\ne 0$. We claim that if $y\to y'\in\mathcal R_u\setminus\widetilde{\mathcal R}_u$, then $g(x-y+y')\ge g(x)$. Indeed, $g$ is the composition of an increasing function with $f$, so it suffices to prove the same inequality for $f$; because $f$ is linear this reduces to showing that $f(y')\ge f(y)$ for such $y\to y'$. But by definition of $\widetilde{\mathcal R}_u$ we have that $f(y)=0$ (specifically, the term $w\cdot y_b$ is zero for all of $\mathcal R_u$, not just $\mathcal R_u\setminus\widetilde{\mathcal R}_u$, and that the term $v\cdot y_u$ is zero is exactly the defining characteristic of $\mathcal R_u\setminus\widetilde{\mathcal R}_u$). Moreover, $f(y')=v\cdot y'_u+w\cdot y'_b=v\cdot y'_u$ exactly as for $f(y)$, and we know that $y'$ and $v$ are both non-negative vectors. All this is to say, for all $y\to y'\in\mathcal R_u\setminus\widetilde{\mathcal R}_u$ we have $f(y')\ge 0=f(y)$, hence $f(x-y+y')\ge f(x)$, hence $g(x-y+y')\ge g(x)$, as claimed. Moreover, $f(y')\ge f(y)$ (hence $g(x-y+y')\ge g(x)$) if $y\to y'\in \mathcal R_m$ by assumption.
    
    Now we turn to the generator. By what was discussed in the above paragraph, we have the inequality
    \begin{align*}
        \mathcal Lg(x)&=\sum_{y\to y'\in\mathcal R}\lambda_{y\to y'}(x)\Big(g(x+y'-y)-g(x)\Big)\\
        &\ge \sum_{y\to y'\in\widetilde{\mathcal R}_u \cup \mathcal R_b}\lambda_{y\to y'}(x)\Big(g(x+y'-y)-g(x)\Big)\\
        &=\sum_{y\to y'\in\widetilde{\mathcal R}_u \cup\mathcal R_b}\lambda_{y\to y'}(x)\frac{f(x+y'-y)-f(x)}{\big(\gamma+f(x)\big)\big(\gamma+f(x+y'-y)\big)}\\
        &=:h(x),
    \end{align*}
    where the last equality is the definition of $h$. At this point, let
    \begin{align*}
        *
        :=
        \sum_{y\to y'\in\widetilde{\mathcal R}_u\cup\mathcal R_b}\lambda_{y\to y'}(x)\big(f(x+y'-y)-f(x)\big)
    \end{align*}
    The difference between $*$ and $(\gamma+f(x))^2h(x)$ is given by
    \begin{align*}
        *-(\gamma+f(x))^2h(x)
        &=\sum_{y\to y'\in\widetilde{\mathcal R}_u\cup\mathcal R_b}\lambda_{y\to y'}(x)\big(f(x+y'-y)-f(x)\big)\left(1-\frac{\gamma+f(x)}{\gamma+f(x+y'-y)}\right)\\
        &=\sum_{y\to y'\in\widetilde{\mathcal R}_u\cup\mathcal R_b}\lambda_{y\to y'}(x)\left(\frac{\big(f(x+y'-y)-f(x)\big)^2}{\gamma+f(x+y'-y)}\right)\\
        &=\sum_{y\to y'\in\widetilde{\mathcal R}_u\cup\mathcal R_b}\lambda_{y\to y'}(x)\left(\frac{\big((y'-y)\cdot(v,w)\big)^2}{\gamma+f(x+y'-y)}\right).
    \end{align*}
    The term $\lambda_{y\to y'}(x)$ in the last line is, by assumption, at-most-linear in $x_u$; specifically, it is linear in $x_u$ with leading coefficient not depending on $x_b$ for $y\to y'\in\mathcal R_u$, and is bounded on $\Xi_c$ for $y\to y'\in\mathcal R_b$. Moreover, for $y\to y'\in\mathcal R_u$ there is a unique species in $\mathcal S_u$ in the support of $y$ by assumption, and for $y\to y'\in\widetilde{\mathcal R}_u\subseteq \mathcal R_u$ we have that $v\cdot y_u\ne 0$ by definition. Accordingly, for $y\to y'\in\widetilde{\mathcal R}_u\subseteq \mathcal R_u$ the unique species in the support of $y$ is also in the support of $v$.
    
    Meanwhile, the numerator of the fraction in the last line does not depend on $x_u$ (or $x_b$) at all. And the denominator is linear in $x_u$ with leading term(s) $v\cdot x_u$. Since $v$ is a non-negative vector by assumption, and since by the previous paragraph $\lambda_{y\to y'}(x)$ does not depend on any coordinate of $x_u$ outside the support of $v$, we conclude that the summand associated with each reaction $y\to y'$ is bounded from above by some finite quantity which could depend on $x_b$ but does not depend on $x_u$. But there are only finitely many reactions, so we conclude that the entire difference is bounded by some expression which possibly depends on $x_b$ but does not depend on $x_u$. Accordingly, if we are able to show that $*\to\infty$ as $v\cdot x_u\to\infty$ for each fixed $x_b$, it will follow that $(\gamma+f(x))^2 h(x)\to\infty$ as $v\cdot x_u\to\infty$ for each fixed $x_b$ as well.

    Now we turn to analyzing $*$. Notice that 
    \begin{align*}
        *=&\sum_{y\to y'\in\widetilde{\mathcal R}_u}\lambda_{y\to y'}(x)\big((y'-y)\cdot(v,w)\big)+\sum_{y\to y'\in\mathcal R_b}\lambda_{y\to y'}(x)\big((y'-y)\cdot(v,w)\big).
    \end{align*}
    We have
    \begin{align*}
        \sum_{y\to y'\in\mathcal R_u}\lambda_{y\to y'}(x)\big((y'-y)\cdot(v,w)\big)
        &=x_u\cdot (vM)\\
        &=\sum_{i=1,\cdots,d_u} (x_u)_i (vM)_i
    \end{align*}
    by equation \eqref{eq:asymptotically-linear} (the $o(\norm{x_u})$ term from that equation vanishes here because we are assuming mass-action kinetics, and all reactions in $\mathcal R_u$ are monomolecular). But the difference between $\mathcal R_u$ and $\widetilde{\mathcal R}_u$ is precisely that the latter omits all reactions $y\to y'$ where the support of $y$ (which is a single species) is not contained in the support of $v$. Accordingly,
    \begin{align*}
        \sum_{y\to y'\in\widetilde{\mathcal R}_u}\lambda_{y\to y'}(x)\big((y'-y)\cdot(v,w)\big)
        &=\sum_{i\in\supp(v)} (x_u)_i (vM)_i
    \end{align*}
    and hence
        \begin{align*}
        *=\sum_{i\in\supp(v)} (x_u)_i (vM)_i+\sum_{y\to y'\in\mathcal R_b}\lambda_{y\to y'}(x)\big((y'-y)\cdot(v,w)\big)
    \end{align*}
    where the latter sum is bounded on $\Xi_c$ by definition of $\mathcal R_b$. Since by assumption $(vM)_i$ is positive for each $i$ in the support of $v$, it follows that for each fixed $x_b$, we have $*\to\infty$ as $(x_u)_i\to\infty$ whenever $i\in\supp(v)$. Since $v$ is non-negative, $v\cdot x_u\to\infty$ iff $(x_u)_i\to\infty$ for some $i\in\supp(v)$, so we can rephrase the last condition as saying that for each fixed $x_b$, we have $*\to\infty$ as $v\cdot x_u\to\infty$. As discussed earlier, since for each fixed $x_b$ the difference between $*$ and $(\gamma+f(x))^2 h(x)$ is bounded from above, we conclude that for each fixed $x_b$ we have $(\gamma+f(x))^2 h(x)\to\infty$ as $v\cdot x_u\to\infty$. But $(\gamma+f(x))^2>0$ by choice of $\gamma$, and hence it must be the case that $h(x)>0$ for $v\cdot x_u$ sufficiently large. But $h(x)$ is a lower bound for $\mathcal Lg(x)$, so we conclude for each fixed $x_b$ that $\mathcal Lg(x)>0$ for $v\cdot x_u$ sufficiently large. But there are only finitely many choices for $x_b$ in $\Xi_c$, so actually $\mathcal Lg(x)>0$ whenever $v\cdot x_u$ sufficiently large relative to $\Xi_c$, as claimed.

    \textbf{Part 2:} By Part 1, there is some number $p>0$ such that for all $x\in\Xi_c$ we have $\mathcal Lg(x)>0$ whenever $v\cdot x_u>p$. Let $p$ be such a number. Fix a particular $x\in \Xi_c$ with the property that $v\cdot x_u>0$. By Corollary 19 from \cite{Cappelletti_Howells_Xu_2026}, applied to the CRN $(\mathcal S_u,\mathcal R_u)$, there exists some state $x^0_u\in\ZZ_{\ge0}^{d_u}$ reachable from $x_u$ via reactions in $\mathcal R_u$ with the property that $v\cdot x^0_u>\max\{p,f(x)\}-w\cdot x_b$. Let $x^0_u$ be such, and let $x^0:=(x^0_u,x_b)$. Notice that $x^0$ is reachable from $x$ because reactions in $\mathcal R_u$ do not change the counts of species in $\mathcal S_b$.

    Now, consider the set $B:=\{z=(z_u,z_b)\in\ZZ_{\ge0}^{d_u}\times\ZZ_{\ge0}^{d_b}:f(z)\le\max\{p,f(x)\}\}$. Since $w$ is negative we have $f(z)\le v\cdot z_u$ for all $z$; it follows that we have $\mathcal Lg(z)>0$ for every $z\notin B$ by choice of $p$. But if $z\in B$, then
    \begin{align*}
        f(z)
        \le\max\{p,f(x)\}
        <v\cdot x^0_u+w\cdot x_b
        =f(x^0)
    \end{align*}
    and hence
    \begin{align*}
        g(z)
        \le 1-\frac1{\gamma+\max\{p,f(x)\}}
        <g(x^0).
    \end{align*}
    Therefore, $\sup_{z\in B}g(z)<g(x^0)$. Now there are two cases. On the one hand, if the restriction of the process to the set of states reachable from $x$ is not explosive, we can apply Theorem \ref{thm:Lyapunov-transience} to conclude that when the process (equivalently, the restricted process) is started in state $x^0$ (which was chosen to be reachable from $x$), the probability that it never reaches $B$ is positive. But again, $x^0$ was chosen to be reachable from $x$, and $x\in B$ by construction, so putting this all together we conclude that when the process is started from $x$ it has a positive probability of never returning to $x$. In other words, $x$ is transient.

    On the other hand, if the restriction of the process to the set of states reachable from $x$ \emph{is} explosive, then by definition there is some state $z$ reachable from $x$ from which the process explodes with positive probability. But then it follows that with positive probability when started from $x$ the process first reaches $z$ and then explodes, and in particular the process explodes with positive probability when started from $x$.

    To see that $x$ is actually evanescent in the former case, notice that $B$ contains all states $z$ with $v\cdot z_u=0$ (here we are using the fact that $p$ is a positive number whereas $w$ is a negative vector). In particular, by above it follows that (a) every state not in $B$ is either transient or explosive, and (b) those states not in $B$ which are reachable from $x$ are transient. Therefore, on the event that the process reaches $x^0$ and then never returns to $B$, the process never enters a recurrent state. By above, this event has positive probability when the process is started from state $x$, so the state $x$ is evanescent by Proposition 1 from \cite{Cappelletti_Howells_Xu_2026}.

    Lastly, it remains to rule out explosion in the case where the rate of every reaction in $\mathcal R_m$ satisfies the linear bound in the statement. Toward this end, consider the function $V$ defined by $V(x)=\norm x_{\ell^1}$. The sublevel sets of $V$ are finite, and
    \begin{align*}
        \mathcal LV(x)
        &=\sum_{y\to y'\in\mathcal R}\lambda_{y\to y'}(x)(\norm{x+y'-y}_{\ell^1}-\norm x_{\ell^1}).
    \end{align*}
    Since $\lambda_{y\to y'}(x)=0$ whenever $x+y'-y$ has any negative entries, the difference $(\norm{x+y'-y}_{\ell^1}-\norm x_{\ell^1})$ doesn't actually depend on $x$ when $\lambda_{y\to y'}(x)>0$. The rates of the reactions in $\mathcal R_u$ are linear in $x_u$, since these reactions are monomolecular with mass-action kinetics, the rates of the reactions in $\mathcal R_b$ are bounded on $\Xi_c$, and the rates of the reactions in $\mathcal R_m$ are bounded by a linear function of $x_u$ for each fixed $x_b$ by assumption. So for fixed $c>0$, by above and the fact that $x_b$ can take only finitely many values for $x\in\Xi_c$, we conclude that on $\Xi_c$ the generator $\mathcal LV$ is bounded uniformly above by a linear function in $x_u$, where the coefficient vector and slope of the linear function depend only on $c$, not on the particular value of $x_b$. It follows that the hypotheses of Theorem \ref{thm:lyapunov-nonexplosivity} are satisfied, and restriction of the process to $\Xi_c$ is not explosive. But as before, the union over $c$ of the $\Xi_c$ is the entire state space, so we conclude that the process as a whole is not explosive in this case, completing the proof.
\end{proof}

With this theorem in hand, we can now get analogs of our recurrence results. First, the following corollary parallels Theorem \ref{thm:positive recurrence-alt}:

\begin{cor}\label{cor:transience-alt}
    Working in the \ALBN{} Setting, assume further that each reaction in $\mathcal R_u$ is monomolecular and endowed with mass-action kinetics. Suppose that there exists a non-zero non-negative vector $v$ such that the vector $vM$ is non-negative, with the property that for each entry in $v$ which is strictly positive, the corresponding entry in $vM$ is also strictly positive. Suppose further that
    \begin{equation*}
        \sum_{y\to y'\in\mathcal{R}_m} a_{y\to y'} v\cdot (y'-y)_u\ge 0 
    \end{equation*}
    for all choices of non-negative integers $a_{y\to y'}$ such that
    \begin{equation*}
        \sum_{y\to y'\in\mathcal{R}_m} a_{y\to y'} (y'-y)_b=0.
    \end{equation*}
    Then for every $x$ with the property that $v\cdot x_u>0$, either the state $x$ is evanescent, or the process explodes with positive probability when started in state $x$. Moreover, if for every reaction $y\to y'\in\mathcal R_m$ and every $x_b$ there is a constant $C$ such that $\lambda_{y\to y'}(x_u, x_b)\leq C(1+\norm{x_u})$ for every $x_u$, then explosion cannot occur and every such state $x$ is actually evanescent.
\end{cor}
\begin{proof}
    Applying Lemma \ref{lem:iff_w_existance} with the vector $-v$ in place of $v$, we get a pair $(-v,w)$ such that $(-v,w)\cdot (y'-y)\le 0$ for all $y\to y'\in\mathcal R_m$. It follows that $(v,-w)$ satisfies the opposite inequality, so the hypotheses of Theorem \ref{thm:transience} are satisfied, with the vector $-w$ in place of $w$ (here it is important that $w$ is a positive vector so that $-w$ is a negative one). The conclusion follows.
\end{proof}

The following corollary is an analog of Corollary \ref{cor:positive recurrence}:

\begin{cor}\label{cor:transience}
    Working in the \ALBN{} Setting, assume further that each reaction in $\mathcal R_u$ is monomolecular and endowed with mass-action kinetics. Suppose that there exists a non-zero non-negative vector $v$ such that the vector $vM$ is non-negative, with the property that for each entry in $v$ which is strictly positive, the corresponding entry in $vM$ is also strictly positive. Suppose further that for each reaction $y\to y'$ in $\mathcal R_m$ such that $v\cdot (y'-y)_u$ is negative, every $C\subseteq\mathcal R_m$ containing $y\to y'$ has at least one strict $\mathcal S_b$-subconservation law. Then for every $x$ with the property that $v\cdot x_u>0$, either the state $x$ is evanescent, or the process explodes with positive probability when started in state $x$. Moreover, if for every reaction $y\to y'\in\mathcal R_m$ and every $x_b$ there is a constant $C$ such that $\lambda_{y\to y'}(x_u, x_b)\leq C(1+\norm{x_u})$ for every $x_u$, then explosion cannot occur and every such state $x$ is actually evanescent.
\end{cor}

\begin{proof}
    Let $\widehat w$ be the vector given to us by Lemma \ref{lem: existance of w}. Combining the hypotheses of this corollary with the conclusions of the lemma, we observe that $\widehat w\cdot(y'-y)_b$ is strictly negative for every reaction $y\to y'\in\mathcal R_m$ for which $v\cdot (y'-y)_u$ is negative, and $\widehat w\cdot(y'-y)_b$ is non-positive for all other reactions $y\to y'\in\mathcal R_m$. Using this, choose $\beta<0$ to be sufficiently negative that $v\cdot(y'-y)_u+\beta \widehat w\cdot (y'-y)_b\ge 0$ for all reactions $y\to y'\in\mathcal R_m$. Taking $w:=\beta \widehat w$, we see that Theorem \ref{thm:transience} applies (indeed, $w$ is a negative vector since $\widehat w$ is a positive vector and $\beta$ is negative), and we are done.
\end{proof}

\section{Examples}\label{sec:examples}

In Theorem \ref{thm:transience}, the conclusion of the theorem is that the CRN is either transient or explosive. It may be surprising to speak of explosivity in the context of linear CRNs, so it is worth stressing the point that it is only the reactions in $\mathcal R_u$ which are linear, and that the rates of the reactions in $\mathcal R_m$ may grow faster than linearly. A concrete example follows.

\begin{ex}\label{ex:explosive}
Consider the mass-action CRN $S\to 2S$ and $2S+E\to 3S+E$.
\end{ex}

\begin{prop}
    The CRN from Example \ref{ex:explosive} satisfies all the hypotheses of Corollary \ref{cor:transience}, and is explosive.
\end{prop}
\begin{proof}
    We take $\mathcal S_u:=\{S\}$ and $\mathcal S_b:=\{E\}$.

    Let $v=(1)=w^0$. Then clearly $w^0$ is a $\mathcal S_b$-subconservation law (indeed, a conservation law), and clearly $v$ is an increasing direction for the $1\times 1$ matrix $M=(\kappa_{S\to 2S})$ associated to $\mathcal S_u$ (indeed, $vM=(\kappa_{S\to 2S})\in\RR^1_{>0}$). The only reaction in $\mathcal R_m$ is $2S+E\to 3S+E$, and $v\cdot(y'-y)_u$ is positive for this reaction (it's exactly one), so $v$ vacuously has the ``further property" discussed in Corollary \ref{cor:transience} (namely, that for each reaction $y\to y'$ in $\mathcal R_m$ such that $v\cdot (y'-y)_u$ is negative, every $C\subseteq\mathcal R_m$ containing $y\to y'$ has at least one strict $\mathcal S_b$-subconservation law). Accordingly, Corollary \ref{cor:transience} applies and the model is either transient, or explosive.

    To see that it is actually explosive, it suffices to notice that when started in the state with at least one $S$ and at least one $E$, it stochastically dominates the one-dimensional CRN $S\to 2S\to 3S$, which is easily seen to be explosive (see e.g.~\cite {Xu_Hansen_Wiuf_2022}).
\end{proof}

The following example illustrates the role of Lemma \ref{lem: existance of w}. Without it, to apply the theorems one would have to have a global $w$ which is an $\mathcal S_b$-subconservation law for $\mathcal R_m$ which is a strict subconservation law for every reaction $y\to y'\in\mathcal R_m$ for which $v\cdot(y'-y)_u$ has the ``wrong sign" (the wrong sign here being positive when we are trying to apply Corollary \ref{cor:positive recurrence} and negative when we are trying to apply Corollary \ref{cor:transience}). But thanks to Lemma \ref{lem: existance of w}, it suffices to find, for each reaction with the wrong sign, a local strict subconservation law.

\begin{ex}\label{ex:illustrates lemma}
    Consider the mass-action CRN $3E+4F\to 2G$ and $S+G\to 2E+F$ and $S+G\to E+3F$ and $0\to S\to 2S$.
\end{ex}

\begin{prop}
    The CRN in Example \ref{ex:illustrates lemma} is transient.
\end{prop}
\begin{proof}
    Let $v=(v_S)=(1)$ and let $w^0=(w^0_E,w^0_F,w^0_G)=(2,1,5)$. Then $vM$ is positive (it's a length-one vector whose only entry is the rate constant for $S\to 2S$) and $w^0$ is an $\mathcal S_b$-subconservation law (indeed, a conservation law). Notice that $\mathcal R_m=\{S+G\to 2E+F, S+G\to E+3F\}$, and $v\cdot(y'-y)=-1<0$ for both reactions $y\to y'\in\mathcal R_m$. So for every non-empty subset of $\mathcal R_m$, we need a vector which serves as a strict $\mathcal S_b$-subconservation law for that subset. Notice that if $z^0=(z^0_E,z^0_F,z^0_G):=(1,1,4)$ and $z^1=(z^1_E,z^1_F,z^1_G):=(4,1,8)$, then $z^0$ is a strict $\mathcal S_b$-subconservation law for both subsets of $\mathcal R_m$ which contain $S+G\to 2E+F$ and $z^1$ is a strict $\mathcal S_b$-subconservation law for $\{S+G\to E+3F\}$. Accordingly, Corollary \ref{cor:transience} applies, and the CRN is transient (explosivity is ruled out by the corollary since the rate of each reaction $y\to y'$ in $\mathcal R_m$ is $\kappa_{y\to y'}x_Sx_G$, linear in $x_S$ for fixed $x_G$).
\end{proof}

Notice that for Example \ref{ex:illustrates lemma}, we don't need to find a global subconservation law $w$ that is negative for both reactions in $\mathcal R_m$ at the same time (and indeed, neither $z^0$ nor $z^1$ fulfills that role). That is the use of Lemma \ref{lem: existance of w}. Of course, if we could find such a $w$, then that would suffice, and indeed Lemma \ref{lem: existance of w} guarantees that at least one such $w$ exists (for instance, $w=(w_E,w_F,w_G)=(1,1,5)$ would have worked here).

The following example demonstrates one danger when attempting to apply the theorem. In particular, it may be tempting to pick a particular $v$ which satisfies the conditions on $v$ and $vM$, and then attempt to find a vector $w$ from there.
This next example shows that this approach may fail even for CRNs to which the theorem could be applied via a more flexible approach. In particular, for some choices of $v$ which satisfy the conditions on $v$ and $vM$ it is not possible to apply the theorem, but for other choices of $v$ it is possible.

The example also serves the dual purpose of showing the importance, in Theorem \ref{thm:transience}, of allowing for vectors $v$ which can have zero coordinates rather than being strictly positive.

\begin{ex}\label{ex:choice of v matters (trans)}
    Consider the mass-action CRN $0\to S\to 2S$ and $0\to P\to 2P$ and $E+S\to E$.
\end{ex}

\begin{prop}
    The CRN in Example \ref{ex:choice of v matters (trans)} is transient.
    
    Moreover, both of the vectors $v^0:=(0,1)$ and $v^1:=(1,1)$ satisfy the condition from Theorem \ref{thm:transience} that $v$ is a nonzero non-negative vector, and $vM$ is a non-negative vector which is positive in all the coordinates in which $v$ is. However, while the theorem can be applied with $v=v^0$, it cannot be applied with $v=v^1$, nor indeed with any vector $v$ whose first coordinate is positive.
\end{prop}

\begin{proof}
    Notice that $M$ is a diagonal matrix with positive entries on the diagonal (specifically, the diagonal entries are equal to the rate constants for $S\to 2S$ and $P\to 2P$). The claim that $v^0$ and $v^1$ satisfy the condition on $v$ and $vM$ follows.

    To see that Theorem \ref{thm:transience} nevertheless cannot be applied with $v$ any vector whose first coordinate is positive, notice that if $v$ is such and $y\to y'=E+S\to E$, then $v\cdot (y'-y)_u<0$. Since $(y'-y)_b=0$ and hence $w\cdot(y'-y)_b=0$ for any $w$, we have $(v,w)\cdot(y'-y)<0$ for any pair $(v,w)$ where the first coordinate of $v$ is positive, thus the theorem cannot be applied.

    Lastly, we claim that Theorem \ref{thm:transience} (indeed, even the weaker Corollary \ref{cor:transience}) can be applied with $v=v^0=(0,1)$. In this case there are no reactions in $\mathcal R_m$ such that $v\cdot (y'-y)_u<0$ (the only reaction in $\mathcal R_m$ is $E+S\to E$, and $v\cdot (y'-y)_u=0$ for this reaction). Therefore, the remaining hypothesis of the corollary (beyond the conditions on $v$ and $vM$ that we already checked) holds vacuously, and we conclude that the CRN is transient, as claimed (as with the previous example, explosivity is ruled out because the rate of $E+S\to E$ is $\kappa_{E+S\to E}x_Ex_S$, linear in $x_S$ for fixed $x_E$).
\end{proof}

This next example shows that the choice of $v$ can also matter when proving positive recurrence, not just transience as in the previous example.

\begin{ex}\label{ex:choice of v matters (PR)}
    Consider the mass-action CRN $0\leftrightarrows S$, $0\leftrightarrows P$, and $S+E\to 2P+E$.
\end{ex}

\begin{prop}
     The CRN from Example \ref{ex:choice of v matters (PR)} is exponentially ergodic.

     Moreover, both of the vectors $v^0:=(2,1)$ and $v^1:=(1,1)$ satisfy the condition from Theorem \ref{thm:positive recurrence-alt} that $v$ is a positive vector and $vM$ is a negative vector. However, while the theorem can be applied with $v=v^0$, it cannot be applied with $v=v^1$.
\end{prop}

\begin{proof}
    That both $v^0$ and $v^1$ are positive is obvious; that both $v^0M$ and $v^1M$ are negative follows from the positivity of $v^0,v^1$ plus the fact that $M$ is a diagonal matrix with negative entries on the diagonal.

    Now observe that if $a_{S+E\to 2P+E}$ is any positive integer, then $\sum_{y\to y'\in\mathcal R_m}a_{y\to y'}(y'-y)_b=0$, since $\mathcal R_m=\{S+E\to 2P+E\}$, and this reaction does not change the value of any bounded species. Accordingly, Theorem \ref{thm:positive recurrence-alt} can be applied with vector $v^i$ iff $v^i\cdot (y'-y)_u\le0$, where $y\to y'=S+E\to 2P+E$. But it is straightforward to check that $v^i\cdot (y'-y)_u=i$ for $i=0,1$, and hence the theorem can be applied with $v=v^0$ but not with $v=v^1$, as claimed.

    To see that applying the theorem gives exponential ergodicity, notice that the restriction of the CRN in question to each stoichiometric compatibility class is irreducible (with the total number of $E$ the only fixed quantity determining the compatibility classes). By definition irreducible processes converge exponentially fast in some (equivalently, any) set of coordinates iff they are exponentially ergodic, so we are done.
\end{proof}

Here is an example where we can apply Theorem \ref{thm:positive recurrence-alt} but not Corollary \ref{cor:positive recurrence}, to show that the former is strictly more general.

\begin{ex}\label{ex:need-stronger-result}
    Consider the mass-action CRN $S\leftrightarrows 0$ and $S+E\leftrightarrows 2S+F$.
\end{ex}

\begin{prop}
    The CRN in Example \ref{ex:need-stronger-result} is exponentially ergodic by Theorem \ref{thm:positive recurrence-alt}, but we cannot use Corollary \ref{cor:positive recurrence} to prove this.
\end{prop}
\begin{proof}
    Let $v=(1)$; observe that $vM$ is negative ($M$ is a $1\times 1$ matrix whose sole element is negative). Furthermore, $\mathcal R_m=\{S+E\to 2S+F, 2S+F\to S+E\}$, and hence if $a_{S+E\to 2S+F}, a_{2S+F\to S+E}$ is any pair of positive integers such that
    \begin{equation*}
        \sum_{y\to y'\in\mathcal{R}_m} a_{y\to y'} (y'-y)_b=0,
    \end{equation*}
    then it must be the case that $a_{S+E\to 2S+F}=a_{2S+F\to S+E}$. Accordingly, the requirement in Theorem \ref{thm:positive recurrence-alt} that
    \begin{equation*}
        \sum_{y\to y'\in\mathcal{R}_m} a_{y\to y'} v\cdot (y'-y)_u\leq 0 
    \end{equation*}
    for all such $a_{S+E\to 2S+F}, a_{2S+F\to S+E}$ reduces to a requirement that
    \begin{equation*}
        \sum_{y\to y'\in\mathcal{R}_m} v\cdot (y'-y)_u\leq 0.
    \end{equation*}
    It is plain, given that the two reactions in $\mathcal R_m$ are the reverse of each other, that this latter quantity is exactly zero, and in particular is non-positive, as desired. It follows that Theorem \ref{thm:positive recurrence-alt} applies, and the CRN converges exponentially fast. To see that it is actually exponentially ergodic, notice that for each stoichiometric compatibility class, the restriction of the CRN to that class is irreducible. By definition irreducible processes converge exponentially fast in some (equivalently, any) set of coordinates iff they are exponentially ergodic, so we get exponential ergodicity as claimed.

    Now we argue that despite the positive recurrence of the CRN, Corollary \ref{cor:positive recurrence} does not apply. Notice that, if $v$ denotes any positive one-dimensional vector, then the reaction $S+E\to 2S+F$ is increasing for $v$ (indeed, if $y\to y'=S+E\to 2S+F$ then $(y'-y)_u=1$ and hence $v\cdot (y'-y)_u=v$). Accordingly, if the corollary is to apply, it must be the case that every $C\subseteq\mathcal R_m$ has at least one strict $\mathcal S_b$-subconservation law. But take $C$ to be all of $\mathcal R_m$ (that is, to consist of both $S+E\to 2S+F$ and $2S+F\to S+E$). Since the reactions are the reverse of each other, any vector $w$ which is negative for the first reaction must assign a positive value to the second, and vice versa. Any strict $\mathcal S_b$-subconservation law would, by definition, assign a negative value to at least one of the two reactions and a non-positive value to the other, and hence no strict $\mathcal S_b$-subconservation law can exist. Thus the corollary does not apply, as claimed.
\end{proof}

\subsection{Michaelis--Menten Mechanisms}

\begin{cor}
    Working in the \ALBN{} Setting, suppose further that the CRN is endowed with mass-action kinetics. Suppose that all reactions in $\mathcal R_m$ take the form $E_i+S_i\to F_i$ for some $S_i\in \mathcal S_u$ and $E_i,F_i\in\mathcal S_b$, with the condition that $E_i\ne F_j$ for all $i,j$.
    \begin{enumerate}
        \item[(a)] If there exists a positive vector $v$ such that the vector $vM$ is negative, then the model is non-explosive and converges exponentially fast in $\mathcal S_u$.

        \item[(b)] Assume that each reaction in $\mathcal R_u$ is monomolecular, and that there exists a non-zero non-negative vector $v$ such that the vector $vM$ is non-negative, with the property that for each entry in $v$ which is strictly positive, the corresponding entry in $vM$ is also strictly positive. Then for every $x$ with the property that $v\cdot x_u>0$, the state $x$ is evanescent.
    \end{enumerate}
\end{cor}

\begin{proof}
    Let $w\in\ZZ^{d_b}_{>0}$ be the vector which assigns $2$ to all bounded species which appear as $E_i$ in some reaction, and $1$ to all other bounded species. The condition that $E_i\ne F_j$ for all $i,j$ means that $w$ assigns $1$ to all bounded species that appear as $F_j$ in some reaction. We conclude that all reactions in $\mathcal R_m$ are negative for $w$, and hence in particular that $w$ is a strict $\mathcal S_b$-subconservation law for every subset of $\mathcal R_m$.

    It follows that in case (a), Corollary \ref{cor:positive recurrence} applies and the model is non-explosive and converges exponentially fast in $\mathcal S_u$, and in case (b), Corollary \ref{cor:transience} applies and for every $x$ with the property that $v\cdot x_u>0$, either the state $x$ is evanescent, or the process explodes with positive probability when started in state $x$. To rule out explosion in case (b), note that the ``moreover" hypothesis of Corollary \ref{cor:transience} (which asks that the rate of each reaction in $\mathcal R_m$ be bounded by a linear function of $x_u$ for each fixed $x_b$) is satisfied here, since the rate of $E_i+S_i\to F_i$ is $\kappa_{E_i+S_i\to F_i}x_{E_i}x_{S_i}$.
\end{proof}

The following example provides an illustration.

\begin{ex}\label{ex:Michaelis--Menten}
    Consider the mass-action CRN $P\leftrightarrows 0\to S\to 2S$ and $S+E\leftrightarrows F\to E+P$.
\end{ex}

It is obvious that the CRN $P\leftrightarrows 0\to S\to 2S$ is transient, since $S$ is produced and never destroyed. Additionally, some thought reveals that if a sufficiently fast reaction is added turning $S$ into $P$, then said CRN would be positive recurrent. One way of thinking about Example \ref{ex:Michaelis--Menten} is as saying that, regardless of the choice of (positive) rate constants, the reactions $S+E\leftrightarrows F\to E+P$ are not ``sufficiently fast".

\begin{prop}
    The CRN in Example \ref{ex:Michaelis--Menten} is transient.
\end{prop}
\begin{proof}
    Let $w^0=(w^0_E,w^0_F)=(1,1)$, and let $v=(v_S,v_P)=(1,0)$. Then the first entry of $vM$ is positive (it's just the rate constant for $S\to 2S$), and so to apply Corollary \ref{cor:transience} it suffices to check that for each reaction $y\to y'$ in $\mathcal R_m$ such that $v\cdot (y'-y)_u$ is negative, every $C\subseteq\mathcal R_m$ containing $y\to y'$ has at least one strict $\mathcal S_b$-subconservation law. But $\mathcal R_m=\{S+E\to F\}$, so it suffices to check that there exists at least one strict $\mathcal S_b$-subconservation law for all of $\mathcal R_m$. In this case $w^0$ does not work, but $w=(w_E,w_F)=(2,1)$ does, so the corollary applies.
\end{proof}

\section{Verifying the hypotheses by linear programming}\label{sec:LP}

The hypotheses of Theorems \ref{thm:positive recurrence-alt} and \ref{thm:transience} consist of the existence of a vector satisfying finitely many linear inequalities. Such existence can be efficiently checked by a linear programming solver \cite{Matousek_Gartner_2007}. This section is devoted to the description of an algorithm that checks the hypotheses of the above results, hence certifies positive recurrence or transience, for some or all choices of rate constants. To be precise, the code checks for some slightly stricter conditions, as explained in Section~\ref{sec:bounded species} below.

The algorithm requires the solution of linear problems with rational data, which can be obtained exactly. In our implementation every answer is exact, hence no tolerance parameter has to be decided a priori: a floating-point solver proposes a solution, or a certificate of infeasibility, which is then checked in rational arithmetic, and an exact solver is called only when the check fails. The exact solver is not always used in order to save computational effort.

The algorithm was implemented in Python (see the section on the use of AI) and applied to large public repositories of reaction network models, not necessarily mass-action. The results of this are reported in Section~\ref{sec:repositories} below. The algorithm and full details on its structure are freely available at
\begin{center}
\url{https://github.com/daniele-cappelletti/bounded-plus-linear-recurrence}
\end{center}

\subsection{Pre-processing phase}\label{sec:bounded species}

The first thing our algorithm does is to check if the model is in the \ALBN{} Setting. 
Denote by 
\begin{equation}\label{eq:subconservation cone}
    \mathcal W:=\left\{u\in\RR^d_{\ge0}\;:\;u\cdot(y'-y)\le0\ \text{ for every } y\to y'\in\mathcal R\right\}
\end{equation}
the set of subconservation laws. $\mathcal W$ is closed under addition and $\supp(u^1+u^2)=\supp(u^1)\cup\supp(u^2)$ for non-negative $u^1,u^2$. Hence, there is a vector in $\mathcal W$ with maximal support; we denote this maximal support by $\mathcal S_b^{\max}$.
The set $\mathcal S_b^{\max}$ is found by solving the linear program
\begin{equation}\label{eq:LP bounded}
    \text{maximize}\ \sum_{j\in\mathcal S}t_j\quad\text{subject to}\quad u\in\mathcal W,\qquad t\le u,\qquad \mathbf 0\le t\le\mathbf 1,
\end{equation}
where $\mathbf 0$ and $\mathbf 1$ denote vectors of zeros and ones. Indeed, the objective function is bounded from above by the cardinality of $\mathcal S_b^{\max}$, which is attainable because $\mathcal W$ is a cone and hence every subconservation law $u$ can be scaled so that its positive entries are all greater than $1$. We note that a similar question is treated in a different fashion in \cite{Gupta_Khammash_2018}, with at most one linear program per species.

The algorithm sets $\mathcal S_b=\mathcal S_b^{\max}$. It then assigns each reaction $y\to y'$ according to the set of species its rate depends on. This set consists of the species appearing in the rate law together with those of the source complex $y$, since the rate is zero in the states where the molecules of $y$ are not available. A rate function of any form is accepted, as a symbolic expression in the counts of the species. If all the species of the set are bounded, the reaction is placed in $\mathcal R_b$. Otherwise, if the rate is a ratio of polynomials in the unbounded species, possibly with non-integer exponents, for any fixed $x_b$, then a sufficient test determines if it is bounded over each set of states with fixed $x_b$, and if the test is positive the reaction is placed in $\mathcal R_b$. Otherwise, the reaction is placed in $\mathcal R_u$ if the set consists of a single unbounded species, with count $(x_u)_m$, and the limit $c$ of the rate divided by $(x_u)_m$ as $(x_u)_m\to\infty$ is shown to exist and to be finite. In the remaining cases it is placed in $\mathcal R_m$, where the rates are not restricted. The matrix $M$ is then computed: its $m$th column is the sum of $c\,(y'-y)_u$ over the reactions $y\to y'\in\mathcal R_u$ whose rate depends on $(x_u)_m$. With this assignment, the matrix $M$ is Metzler, since a reaction of $\mathcal R_u$ whose rate depends on $(x_u)_m$ consumes no species other than the $m$th unbounded one. A rate function must be non-negative and finite: when the rate law of a reaction is not known, or cannot be shown to be non-negative and finite at every state, the algorithm adds the reverse reaction and places both in $\mathcal R_m$. These reverse reactions are added before any other step, so that $\mathcal W$ and $\mathcal S_b^{\max}$ are those of the enlarged network. We note that the algorithm does not require mass-action kinetics and accepts, for example, some Michaelis--Menten or Hill rate functions, which are bounded.

The algorithm therefore loses generality in two places. First, it considers only $\mathcal S_b=\mathcal S_b^{\max}$, while the hypotheses of Theorems \ref{thm:positive recurrence-alt} and \ref{thm:transience} may hold for a smaller set of bounded species and fail for the largest one. Second, for the chosen $\mathcal S_b$ it considers a single assignment of the reactions, and it may miss a choice of the classes allowed by cancellations in \eqref{eq:asymptotically-linear}. One instance of loss of generality is illustrated in Example~\ref{ex:maximal Sb} below. For a given choice of the bounded species and of the classes of reactions, the hypotheses are checked exactly. All choices could in principle be examined by brute force, and we chose a faster procedure at the expense of generality. The user can also supply the set of bounded species and the classes of the reactions; the program then verifies the choice where it can, and reports what it has assumed. For instance, Example~\ref{ex:maximal Sb} is certified when the two reactions with source complex $S+T$ are placed in $\mathcal R_u$.

\begin{ex}\label{ex:maximal Sb}
Consider the mass-action network $S+T\to2S+T$, $S+T\to T$, $S\to0$, $T\to0$ with $\kappa_{S+T\to2S+T}=\kappa_{S+T\to T}$.
\end{ex}
\begin{prop}
In Example \ref{ex:maximal Sb}, the assumptions of Theorem \ref{thm:positive recurrence-alt} hold for $\mathcal S_b=\mathcal S_b^{\max}=\{T\}$, while the algorithm does not certify positive recurrence.
\end{prop}
\begin{proof}
Since the reaction $S+T\to2S+T$ increases the count of $S$ without decreasing the count of any species, no subconservation law is positive on $S$. Hence, $\mathcal S_b^{\max}\subseteq\{T\}$, and equality holds because no reaction increases the count of $T$.

The rate of $T\to0$ is bounded over each set of states with fixed $x_T$, so this reaction can be placed in $\mathcal R_b$. Since $\kappa_{S+T\to2S+T}=\kappa_{S+T\to T}$, the contributions of the two reactions with source complex $S+T$ to the left-hand side of \eqref{eq:asymptotically-linear} cancel, and \eqref{eq:asymptotically-linear} holds with $\mathcal R_u=\{S+T\to2S+T,\ S+T\to T,\ S\to0\}$ and $M=(-\kappa_{S\to0})$. Then $\mathcal R_m$ is empty, and Theorem \ref{thm:positive recurrence-alt} applies with $v=(1)$.

The algorithm instead places the two reactions with source complex $S+T$ in $\mathcal R_m$, because their rates depend on both $S$ and $T$. With this choice the assumptions of Theorem \ref{thm:positive recurrence-alt} do not hold: the reaction $S+T\to2S+T$ does not change the count of $T$, and $v\cdot(y'-y)_u=v_S>0$ for every positive $v$, so the summation condition fails with $a_{S+T\to2S+T}=1$ and $a_{S+T\to T}=0$.

Finally, suppose that $\mathcal R_m$ is required to consist of the reactions whose source complex contains both bounded and unbounded species. For $\mathcal S_b=\emptyset$ every reaction is then in $\mathcal R_u$, the terms of degree two in \eqref{eq:asymptotically-linear} cancel, and \eqref{eq:asymptotically-linear} holds with $M$ the diagonal matrix with diagonal vector $(-\kappa_{S\to0},-\kappa_{T\to0})$, so that Theorem \ref{thm:positive recurrence-alt} applies with $v=(1,1)$. For $\mathcal S_b=\mathcal S_b^{\max}$, the set $\mathcal R_m$ consists of the two reactions with source complex $S+T$, and the assumptions of Theorem \ref{thm:positive recurrence-alt} do not hold, as shown above.
\end{proof}

\subsection{Positive recurrence}\label{sec:recurrence LP}

Lemma \ref{lem:iff_w_existance} says that the summation condition of Theorem \ref{thm:positive recurrence-alt} holds for a given $v$ precisely when some $w\in\RR^{d_b}_{>0}$ satisfies $(v,w)\cdot(y'-y)\le 0$ throughout $\mathcal R_m$. Together with the conditions on $v$ itself this is a system of linear inequalities in the pair $(v,w)$, so the two vectors can be sought simultaneously:
\begin{equation}\label{eq:LP recurrence}
    v\ge\mathbf 1,\qquad w\ge\mathbf 1,\qquad vM\le-\mathbf 1,
    \qquad (v,w)\cdot(y'-y)\le0\ \ \text{ for all } y\to y'\in\mathcal R_m.
\end{equation}
The normalizations are harmless, because every condition involved is positively homogeneous in $(v,w)$ and a common rescaling turns strict inequalities into these. Theorem \ref{thm:positive recurrence-alt} applies to the network if and only if \eqref{eq:LP recurrence} is feasible, a problem in $d_u+d_b$ variables with $d_u+|\mathcal R_m|$ constraints beyond the sign constraints. It is worth stressing that $v$ and $w$ are found together, so no choice of $v$ has to be committed to in advance; Examples \ref{ex:choice of v matters (trans)} and \ref{ex:choice of v matters (PR)} show that such a commitment is otherwise delicate.

Besides the rates of the model, we consider those obtained by multiplying every rate function by its own positive factor, and we call this a choice of the rate constants: under mass-action kinetics the factor is the rate constant, and for any reaction of $\mathcal R_u$ it rescales the limit $c$ of Section~\ref{sec:bounded species}. For $m\in\mathcal S_u$, denote by $\mathcal R_u^m$ the set of the reactions of $\mathcal R_u$ whose rate depends on $(x_u)_m$ and has $c>0$; under mass-action kinetics these are the reactions with source $e_m$. The choice enters \eqref{eq:LP recurrence} through $M$ only, and the limit $c_{y\to y'}$ of each reaction sits in a single column, so that $(vM)_m=\sum c_{y\to y'}\,v\cdot(y'-y)_u$, the sum running over $\mathcal R_u^m$. Hence, two further questions have a linear answer. A pair $(v,w)$ with $v>0$, $w>0$ and $(v,w)\cdot(y'-y)\le0$ on $\mathcal R_m$ satisfies $vM<0$ for every choice of the rate constants if and only if it does so for one choice and $v\cdot(y'-y)_u\le0$ for every $y\to y'\in\mathcal R_u^m$ and every $m\in\mathcal S_u$. Moreover, \eqref{eq:LP recurrence} is feasible for some choice of the rate constants if and only if some pair $(v,w)$ satisfies the constraints of \eqref{eq:LP recurrence} not involving $M$ together with $v\cdot(y'-y)_u\le-1$ for one reaction of $\mathcal R_u^m$, for each $m\in\mathcal S_u$, since the factors of the chosen reactions can then be taken large and the others small. This is a disjunction over one reaction per unbounded species, decided by a depth-first search over the choices, with the linear program solved at each node and the branch abandoned as soon as it is infeasible. The point found at a node is also read: if it satisfies $v\cdot(y'-y)_u<0$ for one reaction of $\mathcal R_u^m$, for every $m$ not yet assigned, a positive multiple of it is a certificate and the search ends. In the worst case the search is exponential in $d_u$. On the networks of Section~\ref{sec:repositories} it solved at most 55 linear programs.

When $\mathcal R_m$ is empty, the bounded species only modulate the inflows of the unbounded ones, and \eqref{eq:LP recurrence} is feasible if and only if $M$ is Hurwitz stable, by Proposition~\ref{prop:dec/inc direction}. The question is then classical, and we only report whether $M$ is Hurwitz stable for every, some or no choice of the rate constants. When $\mathcal R_m$ is not empty, the procedure reports one of four verdicts: no choice of the rate constants, which is exact, since a certificate at some choice would pass the search above; one pair for every choice; some but not every choice, when a certificate exists for some choice and $M$ is not Hurwitz stable for another, where no certificate exists by Proposition~\ref{prop:dec/inc direction}; or none of these, in which case the question whether every choice is certified is left open, as a model may be certified at every choice of the rate constants by pairs that depend on the choice and still fail the one-pair test.

\subsection{Transience}\label{sec:transience LP}

The hypotheses of Theorem \ref{thm:transience} are already linear in $(v,w)$ once the support $I:=\supp(v)$ is fixed:
\begin{equation}\label{eq:LP transience}
    v_i\ge1\ (i\in I),\qquad v_i=0\ (i\notin I),\qquad (vM)_i\ge1\ (i\in I),\qquad w\le-\mathbf 1,
    \qquad (v,w)\cdot(y'-y)\ge0\ \ \text{ for all } y\to y'\in\mathcal R_m,
\end{equation}
where $(vM)_i\ge0$ for $i\notin I$ holds automatically because $M$ is Metzler. By Proposition \ref{prop:Hurwitz-unstable} no admissible $v$ exists unless $M$ is Hurwitz unstable. The support is a discrete unknown, but the supports for which \eqref{eq:LP transience} is feasible are closed under union, since the sum of two solutions is a solution with the union of their supports. Hence, there is a largest such support $I^*$, which is the largest set of unbounded species to which Theorem \ref{thm:transience} applies, and it is found directly. Write $w=-z$ with $z\ge0$ and add one auxiliary variable $t_i$ per unbounded species. For a set $J\subseteq\mathcal S_u$ consider the cone $C_J$ of the vectors $(v,z,t)$ with $v\ge0$ vanishing outside $J$, $vM\ge0$, $0\le t\le v$, $t\le vM$, $z\ge0$ and $(v,-z)\cdot(y'-y)\ge0$ on $\mathcal R_m$. A solution of \eqref{eq:LP transience} with support $I\subseteq J$ gives a point of $C_J$ with $t$ positive on $I$ and $z$ positive, and conversely a point of $C_J$ with $t$ positive on $J$ and $z$ positive is, after rescaling, a solution with support $J$. The largest set of coordinates of $(t,z)$ which can be made positive on $C_J$ is computed by the program \eqref{eq:LP bounded}, with $C_J$ in place of $\mathcal W$ and the coordinates of $(t,z)$ in place of those of $u$. If it does not contain every coordinate of $z$, there is no solution at all. If it contains every coordinate of $z$ and $t_i$ for every $i\in J$, then $J=I^*$. Otherwise, $I^*$ is contained in the set $J'$ of the $i\in J$ with $t_i$ in it, and $J$ is replaced by $J'$. Starting from $J=\mathcal S_u$, at most $d_u$ replacements take place.

As in the previous subsection, a solution valid for every choice of the rate constants is obtained by adding to $C_J$ the constraints $v\cdot(y'-y)_u\ge0$ for every $y\to y'\in\mathcal R_u$, and a solution valid for some choice of the rate constants needs, for every $i$ in its support, a reaction with source $e_i$ and $v\cdot(y'-y)_u>0$. The latter is decided by a depth-first search of the same kind, where every unbounded species is either left out of the support or assigned one of its reactions, and once a solution is found each species outside its support is tried in turn, since supports are again closed under union. Theorem \ref{thm:transience} asks for mass-action kinetics on $\mathcal R_u$, and this phase is run only when every reaction of $\mathcal R_u$ is of that form. When $\mathcal R_m$ is empty, Theorem \ref{thm:transience} applies if and only if $M$ is Hurwitz unstable, by Proposition \ref{prop:Hurwitz-unstable}. The last part of Theorem \ref{thm:transience} excludes explosion when the rates of the reactions of $\mathcal R_m$ grow at most linearly in $x_u$. The procedure reports this conclusion when every reaction of $\mathcal R_m$ has mass-action kinetics and a source complex with at most one molecule of unbounded species, and the weaker one otherwise.

\subsection{Three model repositories}\label{sec:repositories}

We ran the procedure on the curated and the non-curated branches of the BioModels database \cite{BioModels} and on JWS Online \cite{JWS_Online}. The models are distributed as files in the Systems Biology Markup Language (SBML) \cite{Hucka_2003}. Every reaction carries the rate law written in the SBML file, with parameters and compartment sizes replaced by their values or formulas, and species defined by assignment rules replaced by their formulas. A net rate with negative terms is split into one reaction per direction, and a rate law is read as zero in the states where the reactants of its reaction, as listed in the file, are not available. A rate law which is a polynomial in the counts of the species with positive coefficients is read as mass action: each term $k\,x^a$ is the rate of a reaction with source complex $a$, rate constant $k$ and the reaction vector of the original reaction, provided that the resulting product complexes are non-negative. For example, a transport flux written as $0\to c$ with rate $k\,x_{cer}$, which is common in these models, becomes the reaction $cer\to cer+c$ with rate constant $k$, and $A\to B$ with rate $k\,x_A^2$ becomes $2A\to A+B$. This changes neither the rate functions nor the reaction vectors, and a model whose rate laws are all of this form is counted as a mass-action model. The rate $k\,x^a$ is that of deterministic mass-action kinetics, which coincides with the stochastic one when no exponent exceeds one, as for the reactions of $\mathcal R_u$ in Theorem \ref{thm:transience}, and differs from it by terms of lower degree otherwise. Similarly, a species that a reaction does not change, listed in the file as a modifier or with stoichiometric coefficient zero, enters both complexes with the exponent it has in the rate law, when the rate law is that power times a factor not involving the species, and is otherwise left out of the complexes. An SBML file may also contain events and rate rules. An event assigns new values to some quantities of the model at the instant in which a given condition on the state or on time becomes true, as the halving of the cell mass at division in a model of the cell cycle, or the administration of a dose at a given time. A rate rule is a differential equation for a quantity of the model that the reactions do not change. A model is set aside when it has events or rate rules, when a rate law depends on time, or when it has algebraic rules or stoichiometric coefficients that are not constant, since it is then not a time-homogeneous reaction network. The questions asked are those of Sections~\ref{sec:recurrence LP} and~\ref{sec:transience LP}, for every and for some choice of the rate constants in the sense of Section~\ref{sec:recurrence LP}. Every model is given two minutes to be read and two minutes to be analysed, with at most 6 GB of memory for the analysis. Table~\ref{tab:funnel} gives the outcome. The repositories overlap, since JWS Online carries copies of curated models. The computations were run on a laptop with an Intel Core i7-8565U processor (4 cores, 1.8 GHz) and 16 GB of memory, with four models analysed in parallel. Reading and analysing all the models took about 6 minutes for the curated branch, 35 minutes for the non-curated branch, and 6 minutes for JWS Online.

\begin{table}[htbp]
\centering\footnotesize
\begin{tabular}{lrrr}
\hline
 & BioModels, curated & BioModels, non-curated & JWS Online\\
\hline
models & 1096 & 1462 & 676\\
unusable: no reaction network, or the file could not be read & 134 & 308 & 3\\
set aside: not a time-homogeneous reaction network & 291 & 146 & 123\\
non-integer stoichiometric coefficients & 36 & 311 & 51\\
every species bounded & 160 & 372 & 110\\
not analysed within the limits of time and memory & 1 & 15 & 1\\
\hline
at least one unbounded species & 474 & 310 & 388\\
\qquad certified for some choice of the rate constants & 117 & 60 & 103\\
\qquad\qquad with a rate law that is not mass action & 74 & 20 & 56\\
\qquad certified by one pair $(v,w)$ for every choice & 56 & 22 & 47\\
\hline
Theorem \ref{thm:transience} applicable: $\mathcal R_u$ monomolecular, mass action & 455 & 301 & 369\\
\qquad transience certified for some choice of the rate constants & 7 & 8 & 8\\
\qquad\qquad with a rate law that is not mass action, outside $\mathcal R_u$ & 5 & 5 & 3\\
\hline
\end{tabular}
\caption{The procedure on three model repositories. A model is set aside when it has events or rate rules, when a rate law depends on time, or when it has algebraic rules or stoichiometric coefficients that are not constant. A reaction which fits neither $\mathcal R_b$ nor $\mathcal R_u$ is placed in $\mathcal R_m$.}
\label{tab:funnel}
\end{table}

Table~\ref{tab:verdicts} splits the models with at least one unbounded species according to the verdicts of Section~\ref{sec:recurrence LP}. When $\mathcal R_m$ is empty, whether Theorem \ref{thm:positive recurrence-alt} applies is decided by $M$ being Hurwitz stable.

\begin{table}[htbp]
\centering\footnotesize
\begin{tabular}{lrrr}
\hline
 & BioModels, curated & BioModels, non-curated & JWS Online\\
\hline
$\mathcal R_m$ empty & 54 & 42 & 65\\
\qquad $M$ Hurwitz stable for every choice of the rate constants & 29 & 18 & 26\\
\qquad\qquad with a single vector $v$ for every choice & 22 & 4 & 15\\
\qquad $M$ Hurwitz stable for some but not every choice & 1 & 3 & 3\\
\qquad $M$ Hurwitz stable for no choice & 24 & 21 & 36\\
\hline
$\mathcal R_m$ not empty & 420 & 268 & 323\\
\qquad certified for no choice of the rate constants & 333 & 229 & 249\\
\qquad certified by one pair $(v,w)$ for every choice & 34 & 18 & 32\\
\qquad certified for some but not every choice & 12 & 2 & 6\\
\qquad certified for some choice, open for the others & 41 & 19 & 36\\
\hline
\end{tabular}
\caption{The models with at least one unbounded species, according to the verdicts of Section~\ref{sec:recurrence LP}.}
\label{tab:verdicts}
\end{table}

Theorem \ref{thm:transience} certifies transience for some choice of the rate constants on the models counted in Table~\ref{tab:funnel}. In ten of them positive recurrence is certified for other choices: in six $\mathcal R_m$ is empty and $M$ is Hurwitz stable for other choices, and in four $\mathcal R_m$ is not empty and Theorem \ref{thm:positive recurrence-alt} applies for other choices. In fifteen of them $\mathcal R_m$ is not empty. Explosion is excluded in one of these; in the other fourteen the rates of the reactions in $\mathcal R_m$ are not shown to grow at most linearly, so the conclusion is that the states with $v\cdot x_u>0$ are evanescent or the process explodes.

\subsection{Related work}\label{sec:related work}

Linear programming has been used before to certify the stability of stochastic reaction networks. In \cite{Gupta_Briat_Khammash_2014}, ergodicity is certified by a linear Lyapunov function $V(x)=v\cdot x$, with $v$ a positive vector, and the search for $v$ is recast as a linear program. Their program, which is restricted to mass-action kinetics, is neither strictly more general, nor strictly less general, than ours. They allow up to bimolecular reactions, as long as the bimolecular reactions behave well, in a precise sense, with respect to the monomolecular reactions. On the one hand, our setup allows for something like this (in fact we do allow for more than bimolecular reactions), but it can be less general because their version is done in aggregate rather than reaction by reaction (though it should be possible to modify our setup to include their idea). On the other hand, their program cannot certify stability for models where reactions contribute in an undesired but limited way to the generator of the linear Lyapunov function, because they do not distinguish between bounded and unbounded species. Moreover, their method concerns ergodicity only, with no counterpart to our system of constraints \eqref{eq:LP transience}.

First, Table~\ref{tab:comparison} compares the two on the certified models with mass-action kinetics throughout, to which the linear programs of \cite{Gupta_Briat_Khammash_2014} apply. Note in particular that for the models with no bounded species and $\mathcal R_m$ empty, our \eqref{eq:LP recurrence} simplifies to exactly their program, and hence the second and third lines of Table~\ref{tab:comparison} are exactly the same. Next, Table~\ref{tab:beyond} lists exactly the certified positive recurrent mass-action models with a non-negative conservation law $u\ne0$; since $u\cdot x$ is constant along every trajectory, no function $v\cdot x$ with $v>0$ satisfies $\mathcal L(v\cdot x)\le-c\,v\cdot x+d$ on the whole orthant, whatever the rate constants, so their program is infeasible on these models. Finally, Table~\ref{tab:converse} lists the twelve mass-action models certified by their optimization problem~13, run with all rate constants equal to one, which our \eqref{eq:LP recurrence} certifies for no choice of the rate constants. The reason our algorithm fails for the models in Table~\ref{tab:converse} is the following: for the reactions with a common bimolecular source complex optimization problem~13 constrains the sum of the terms $\kappa_{y\to y'}\,v\cdot(y'-y)$, whereas Theorem \ref{thm:positive recurrence-alt} constrains each reaction of $\mathcal R_m$.

\begin{table}[htbp]
\centering\footnotesize
\begin{tabular}{lrrr}
\hline
 & BioModels, curated & BioModels, non-curated & JWS Online\\
\hline
mass-action models certified by Theorem \ref{thm:positive recurrence-alt} & 43 & 40 & 47\\
\qquad no bounded species, $\mathcal R_m$ empty & 2 & 5 & 6\\
\qquad\qquad certified by optimization problem~13 of \cite{Gupta_Briat_Khammash_2014} & 2 & 5 & 6\\
\qquad no bounded species, $\mathcal R_m$ not empty & 20 & 3 & 20\\
\qquad\qquad certified by optimization problem~13 of \cite{Gupta_Briat_Khammash_2014} & 11 & 3 & 16\\
\qquad bounded species without non-negative conservation law & 4 & 7 & 6\\
\qquad\qquad certified by optimization problem~13 of \cite{Gupta_Briat_Khammash_2014} & 0 & 7 & 5\\
\qquad bounded species with non-negative conservation law & 17 & 25 & 15\\
\qquad\qquad certified by optimization problem~13 of \cite{Gupta_Briat_Khammash_2014} & 0 & 0 & 0\\
\hline
\end{tabular}
\caption{The models with mass-action kinetics throughout for which Theorem \ref{thm:positive recurrence-alt} certifies positive recurrence, and those among them certified by optimization problem~13 of \cite{Gupta_Briat_Khammash_2014}, run with all rate constants equal to one. The last row is all zeros because (as discussed above) their program is not able to handle the case where there is a non-negative conservation law. The models of the penultimate row are listed in Table~\ref{tab:beyond}.}
\label{tab:comparison}
\end{table}

\begin{table}[htbp]
\centering\footnotesize
\begin{tabular}{llrrrrrl}
\hline
model & identifiers & $|\mathcal S|$ & $|\mathcal R|$ & $|\mathcal S_b|$ & $|\mathcal S_u|$ & $|\mathcal R_m|$ & certified for\\
\hline
Vilar 2002, circadian oscillator & \texttt{BIOMD0000000035}, \texttt{vilar1} & 9 & 16 & 4 & 5 & 3 & some $\kappa$\\
Yi 2003, G protein cycle & \texttt{BIOMD0000000072} & 7 & 8 & 6 & 1 & 1 & every $\kappa$\\
Yamada 2003, JAK/STAT & \texttt{BIOMD0000000094}, \texttt{yamada2} & 33 & 70 & 32 & 1 & 4 & every $\kappa$\\
O'Dea 2007, I$\kappa$B metabolism & \texttt{BIOMD0000000147}, \texttt{MODEL1908270002}, & 24 & 69 & 15 & 9 & 9 & some $\kappa$\\
 & \texttt{odea1} & & & & & & \\
Ihekwaba 2004, NF-$\kappa$B & \texttt{BIOMD0000000230}, \texttt{ihekwaba}, & 24 & 64 & 15 & 9 & 9 & some $\kappa$\\
 & \texttt{ihekwaba1} & & & & & & \\
Becker 2010, EpoR & \texttt{BIOMD0000000271}, \texttt{BIOMD0000000272}, & 6 & 8 & 5 & 1 & 1 & every $\kappa$\\
 & \texttt{becker1}, \texttt{becker2} & & & & & & \\
Montagne 2011, DNA oscillator & \texttt{BIOMD0000000315}, \texttt{montagne1} & 19 & 42 & 16 & 3 & 17 & every $\kappa$\\
Cookson 2011, enzymatic queueing & \texttt{BIOMD0000000405} & 6 & 8 & 4 & 2 & 2 & every $\kappa$\\
Band 2012, auxin sensor DII-Venus & \texttt{BIOMD0000000413}, \texttt{band1} & 5 & 9 & 3 & 2 & 2 & every $\kappa$\\
Schmitz 2014, RNA triplex formation & \texttt{BIOMD0000000530} & 10 & 17 & 3 & 7 & 3 & some $\kappa$\\
Fran\c{c}ois 2005, mixed feedback loop & \texttt{BIOMD0000000539}, \texttt{francois1} & 6 & 11 & 2 & 4 & 2 & some $\kappa$\\
Barr 2016, G1/S transition & \texttt{BIOMD0000000646} & 11 & 43 & 4 & 7 & 21 & every $\kappa$\\
Mager 2005, drug disposition & \texttt{BIOMD0000000765} & 4 & 5 & 1 & 3 & 1 & some $\kappa$\\
Simon 2019, p100 processing & \texttt{BIOMD0000000868} & 4 & 6 & 2 & 2 & 1 & every $\kappa$\\
 & \texttt{BIOMD0000000870} & 6 & 12 & 3 & 3 & 3 & every $\kappa$\\
 & \texttt{BIOMD0000000871} & 8 & 17 & 3 & 5 & 4 & every $\kappa$\\
Rantasalo 2016, expression modulator & \texttt{MODEL1510230001}, \texttt{MODEL1510230002}, & 13 & 18 & 8 & 5 & 1 & some $\kappa$\\
 & \texttt{MODEL1510230003} & & & & & & \\
 & \texttt{MODEL1510230004}, \texttt{MODEL1510230005} & 18 & 22 & 13 & 5 & 1 & some $\kappa$\\
Llor\'ens-Rico 2016, antisense RNA & \texttt{MODEL1511170000}, \texttt{MODEL1511170001} & 5 & 8 & 2 & 3 & 2 & every $\kappa$\\
 & \texttt{MODEL1511170002} & 6 & 10 & 2 & 4 & 2 & every $\kappa$\\
cardiomyocyte telomere damage & \texttt{MODEL1608250001} & 7 & 6 & 6 & 1 & 4 & every $\kappa$\\
Guisoni 2016, cis-regulatory system & \texttt{MODEL1611030000} & 5 & 8 & 4 & 1 & 3 & every $\kappa$\\
Proctor 2017, microRNA for muscle & \texttt{MODEL1704110000} & 9 & 17 & 4 & 5 & 3 & some $\kappa$\\
 & \texttt{MODEL1704110001} & 16 & 31 & 4 & 12 & 5 & some $\kappa$\\
 & \texttt{MODEL1704110002} & 11 & 17 & 5 & 6 & 3 & some $\kappa$\\
 & \texttt{MODEL1704110003} & 14 & 20 & 9 & 5 & 2 & some $\kappa$\\
 & \texttt{MODEL1704110004} & 46 & 84 & 21 & 25 & 16 & some $\kappa$\\
Bidot 2008, T cell activation & \texttt{MODEL1910290003} & 25 & 50 & 13 & 12 & 6 & some $\kappa$\\
Maier 2022, type I interferon & \texttt{MODEL2210070001} & 44 & 62 & 31 & 13 & 3 & some $\kappa$\\
\texttt{cell\_cycle\_v4\_0\_0rs} & \texttt{MODEL2401050001} & 124 & 644 & 76 & 48 & 363 & every $\kappa$\\
Kierzek 2001, LacZ expression & \texttt{MODEL4821294342} & 8 & 11 & 3 & 5 & 0 & every $\kappa$\\
Basak 2007, NF-$\kappa$B signaling & \texttt{MODEL8478881246} & 32 & 98 & 20 & 12 & 12 & some $\kappa$\\
Hayer 2005, AMPAR trafficking & \texttt{MODEL9086628127} & 14 & 25 & 9 & 5 & 1 & every $\kappa$\\
Hayer 2005, CaMKII & \texttt{MODEL9086926384} & 72 & 157 & 69 & 3 & 11 & every $\kappa$\\
Ajay and Bhalla 2007, bistable model & \texttt{MODEL9147091146} & 71 & 142 & 69 & 2 & 9 & every $\kappa$\\
Ajay and Bhalla 2007, PKM & \texttt{MODEL9147232940} & 59 & 103 & 57 & 2 & 8 & every $\kappa$\\
Figueiredo 2009, IL-10 production & \texttt{figueiredo1} & 12 & 16 & 9 & 3 & 0 & every $\kappa$\\
\texttt{kintutd} & \texttt{kintutd} & 3 & 8 & 2 & 1 & 1 & every $\kappa$\\
Kolodkin 2010, nuclear receptor signaling & \texttt{kolodkin1} & 3 & 4 & 2 & 1 & 1 & every $\kappa$\\
 & \texttt{kolodkin2} & 5 & 6 & 4 & 1 & 1 & every $\kappa$\\
Leroux 2013, trypanothione synthetase & \texttt{leroux2} & 21 & 52 & 20 & 1 & 0 & every $\kappa$\\
\hline
\end{tabular}
\caption{The mass-action models for which Theorem \ref{thm:positive recurrence-alt} certifies positive recurrence and which carry a non-negative conservation law, so that the program of \cite{Gupta_Briat_Khammash_2014} is infeasible on them for every choice of the rate constants. Models listed together are copies or variants of the same sizes. The identifiers starting with \texttt{BIOMD} or \texttt{MODEL} are those of BioModels, the others those of JWS Online; the models of the last five rows are in JWS Online only. Sizes refer to the network after the polynomial rate laws are read as mass action. The last column says whether positive recurrence is certified for every choice of the rate constants or for some choice.}
\label{tab:beyond}
\end{table}

\begin{table}[htbp]
\centering\footnotesize
\begin{tabular}{llrrrrr}
\hline
model & identifiers & $|\mathcal S|$ & $|\mathcal R|$ & $|\mathcal S_b|$ & $|\mathcal S_u|$ & $|\mathcal R_m|$\\
\hline
Piedrafita 2010, self-maintaining metabolic system & \texttt{BIOMD0000000257}, \texttt{piedrafita1} & 8 & 19 & 0 & 8 & 4\\
Kuznetsov 2016, $\alpha$-synuclein aggregation & \texttt{BIOMD0000000615} & 4 & 15 & 0 & 4 & 4\\
Wodarz 2007, cytomegalovirus infection & \texttt{BIOMD0000000687} & 15 & 26 & 9 & 6 & 6\\
 & \texttt{BIOMD0000000688} & 16 & 32 & 9 & 7 & 10\\
Wang 2016, oncolytic M1 virus & \texttt{BIOMD0000000780} & 4 & 12 & 0 & 4 & 6\\
 & \texttt{BIOMD0000000781} & 3 & 8 & 0 & 3 & 4\\
 & \texttt{BIOMD0000000782} & 2 & 5 & 0 & 2 & 2\\
Anderson 1989, host-parasite interactions & \texttt{anderson1} & 4 & 11 & 0 & 4 & 5\\
\texttt{callaway1} & \texttt{callaway1} & 4 & 10 & 0 & 4 & 3\\
\texttt{callaway2} & \texttt{callaway2} & 4 & 10 & 0 & 4 & 3\\
\texttt{niger1} & \texttt{niger1} & 9 & 32 & 0 & 9 & 15\\
\hline
\end{tabular}
\caption{The twelve mass-action models certified by optimization problem~13 of \cite{Gupta_Briat_Khammash_2014}, run with all rate constants equal to one, which Theorem \ref{thm:positive recurrence-alt} certifies for no choice of the rate constants: seven in the curated branch of BioModels and five in JWS Online. Models listed together, identifiers and sizes are as in Table~\ref{tab:beyond}.}
\label{tab:converse}
\end{table}

\section*{Use of AI}
The design of the project, the main results and their proofs, and the idea of verifying the hypotheses by linear programming are due to the authors and predate any use of AI in this project. Claude (Anthropic; models Fable 5.2, Fable 5.1, and Opus 5.5) was used to write the code implementing the algorithm of Section~\ref{sec:LP}, to download and parse the model repositories, and to apply the algorithm to them. The authors specified the classes of reactions and the questions to be answered. In writing the code, Claude devised several steps of the procedure: the linear program \eqref{eq:LP bounded}, with which the set of bounded species is made as large as possible, where the approach of \cite{Gupta_Khammash_2018} takes up to one linear program per species; the tests placing a reaction in $\mathcal R_b$ or $\mathcal R_u$; the exact verification of the solutions; the treatment of the rate constants in Section~\ref{sec:recurrence LP}; and the reading of the rate laws of the repositories as reaction networks. The analysis of the results was guided by the authors, who chose what to compute and how to report it, and interpreted the outcome; for instance, the comparison with the conditions of \cite{Gupta_Briat_Khammash_2014} was suggested by the authors. Claude was also used to review the manuscript, both the mathematics and the text, and found only minor errors in some statements and proofs of an earlier version, which were then corrected. Moreover, Claude was used to explore whether the results could be made more general. Claude also found a counterexample to a conjecture of the authors, namely that, if $\mathcal R_m$ consists of the reactions whose source complex contains both bounded and unbounded species and the hypotheses of Theorem~\ref{thm:positive recurrence-alt} hold for some choice of the bounded species, then they also hold when the set of bounded species is made as large as possible; the counterexample is the network of Example~\ref{ex:maximal Sb}. Finally, Claude drafted parts of Section~\ref{sec:LP} and suggested sentences in the introduction and minor edits throughout the text. The authors checked all the content and take full responsibility for it.

\section*{Acknowledgments}

This work was supported in part by the National Research Foundation of Korea (NRF) grant funded by the Korea government (MSIT) (RS-2023-00219980) and by the Ministero dell'Università e della Ricerca PRIN grant number 2022XRWY7W.

\section*{Appendix}

\renewcommand{\thesection}{A}
\setcounter{subsection}{0}

The section is for various background results which are needed. Almost all results below are copied from \cite{Cappelletti_Howells_Xu_2026}, though most (if not all) of them predate that paper.

\subsection{Lyapunov function results}

One result which was not explicitly used in \cite{Cappelletti_Howells_Xu_2026} but which we use explicitly here is the following, which is a corollary of Theorem 2.1 in \cite{Meyn_Tweedie_1993}.

\begin{theorem}\label{thm:lyapunov-nonexplosivity}
Let $X$ be a continuous-time Markov chain on a countable state space $\mathbb S$ with generator $\mathcal L$. Suppose $V$ is a function on $\mathbb S$ which satisfies $V\to\infty$ in the sense that $\{x\in\mathbb S:V(x)<y\}$ is finite for every $y\in(-\infty,\infty)$. If there are constants $c,d\ge 0$ so that $\mathcal LV(x)\le cV(x)+d$ for all $x$, then $X$ is not explosive.
\end{theorem}

The following result is a Lyapunov criterion for exponentially fast convergence, which was proved in \cite{Cappelletti_Howells_Xu_2026} where the notion of a process converging exponentially fast was defined.

\begin{theorem}\label{thm:Lyapunov-exponential-ergodicity}
    Let $X$ be a continuous-time Markov chain on a countable discrete state space $\mathbb S$ with generator $\mathcal L$. Suppose that there exists a function $V:\mathbb S\to[0,\infty)$ and constants $c\in(0,\infty)$ and $d\in\RR$ such that $\{x\in\mathbb{S}\,:\,V(x)\leq R\}$ is finite for all $R\in [0,\infty)$ and
    \[
    \mathcal LV(x)\le -cV(x)+d
    \]
    for every $x\in\mathbb S$. Then $X$ converges exponentially fast.
\begin{proof}
    See Theorem 48 in \cite{Cappelletti_Howells_Xu_2026}.
\end{proof}
\end{theorem}

Above, we made use of the following result to prove transience. For a proof of the version given here, see for instance the appendix of \cite{Anderson_Howells_2023}.

\begin{theorem}\label{thm:Lyapunov-transience}
    Let $X$ be a non-explosive continuous-time Markov chain on a countable discrete state space $\mathbb S$ with generator $\mathcal L$. Let $B\subset\mathbb S$, and let $\tau_B$ be the time for the process to enter $B$. Suppose there is some bounded function $V$ such that for all $x\in B^c$,
    \[
    \mathcal LV(x)\ge0.
    \]
    Then $\PP_{x_0}(\tau_B<\infty)<1$ for any $x_0$ such that
    \[
    \sup_{x\in B}V(x)<V(x_0).
    \]
\end{theorem}

\subsection{Linear algebra results}\label{sec:lin-alg}

This section summarizes some definitions and results from linear algebra. No originality is claimed.

A matrix $M=(m_{ij})$ is said to be \emph{Metzler} if $m_{ij}\ge0$ whenever $i\ne j$. A matrix $M$ (not necessarily Metzler) is said to be \emph{Hurwitz stable} if every eigenvalue of $M$ has strictly negative real part; on the other hand, if there exists an eigenvalue of $M$ with strictly positive real part then $M$ is said to be \emph{Hurwitz unstable}.

A $d\times d$ matrix $M$ \emph{has an increasing direction} if there exists a $w\in\RR^d_{>0}$ such that $wM\in\RR^d_{>0}$, and such a $w$ is called an \emph{increasing direction for $M$}. Similarly, if there is a $w\in\RR^d_{>0}$ such that $wM\in\RR^d_{<0}$, we say $w$ is a \emph{decreasing direction for $M$} and that $M$ \emph{has a decreasing direction}.

\begin{prop}\label{prop:dec/inc direction}
Let $M$ be a Metzler matrix. Then $M$ has decreasing direction iff $M$ is Hurwitz stable.
\end{prop}

\begin{proof}
    This follows from \cite[Theorem 2.3($I_{28}$)]{Berman_Plemmons_1994}; see also \cite[Theorem 2.5.3 (2.5.3.12)]{Horn_Johnson_1991}.
\end{proof}

\begin{prop}\label{prop:Hurwitz-unstable}
Let $M=(m_{ij})$ be a $d\times d$ Metzler matrix. Then the following are equivalent:
\begin{enumerate}
    \item[(i)] There exists some nonzero $v\in\RR^d_{\ge0}$ such that $(vM)_i$, the $i$-th entry of the vector $vM$, is strictly positive whenever $v_i>0$.

    \item[(ii)] $M$ is Hurwitz unstable.
\end{enumerate}
\end{prop}

\begin{proof}
See Proposition 54 in \cite{Cappelletti_Howells_Xu_2026}.
\end{proof}

There are several versions of Farkas' Lemma in the literature. The following appears, for instance, as Proposition 6.4.3(iii) in \cite{Matousek_Gartner_2007}, and as Corollary 7.1e in \cite{Schrijver_1998}.
\begin{lemma}[Farkas' Lemma]\label{lem:farkas}
    Let $A$ be a real matrix with $m$ rows and $n$ columns, and let $b\in\RR^m$ be a vector. Then there exists $\widehat{x}\in\RR^{n}$ such that $A\widehat{x}\le b$ if and only if every $x\in\RR^m_{\ge0}$ with $x^\intercal A = 0$ also satisfies $x\cdot b\ge 0$.
\end{lemma}

\begin{proof}
    See Corollary 7.1e in \cite{Schrijver_1998}.
\end{proof}

The result we want for our purposes is actually a bit stronger than Farkas' Lemma. Though we strongly suspect that it is known, we were not able to find a proof or even the statement in the literature. We gave this stronger result the name ``Integer Farkas' Lemma", which we felt was natural because the result is just Farkas' lemma with several real quantities (specifically, the matrix $A$ and the vector $x$) replaced with integer quantities. However, we should take a moment to square this name with the claim, found in multiple places in the literature, that no integer version of Farkas' Lemma exists (for just one example, in Schrijver one learns that ``no satisfactory [analog] of Farkas' lemma" has been found in the integer programming setting \cite[p. 227]{Schrijver_1998}). The reason is that Farkas' lemma gives an algorithm for deciding whether the equation $A\widehat x\le b$ has a solution $\widehat x\in\RR^n$, and the analog of Farkas' lemma imagined in \cite{Schrijver_1998} would give a polynomial-time algorithm for deciding whether $A\widehat x\le b$ has an integer solution $\widehat x\in\ZZ^n$; since this problem is known to be NP-hard no polynomial-time algorithm is expected to exist. However, the version of Farkas' lemma, below, which is useful for us still gives conditions for there to be \emph{real} solutions to the equation $A\widehat{x}\le b$, and hence is not vulnerable to the same objection.

\begin{lemma}[Integer Farkas' Lemma]\label{lem:integer farkas}
    Let $A$ be a matrix of integers with $m$ rows and $n$ columns, and let $b\in\RR^m$ be a real vector. Then there exists $\widehat{x}\in\RR^{n}$ such that $A\widehat{x}\le b$ if and only if every nonnegative integer vector $x\in\ZZ^m_{\ge0}$ with $x^\intercal A = 0$ also satisfies $x\cdot b\ge 0$.
\end{lemma}

\begin{proof}[Proof of Lemma \ref{lem:integer farkas}]
    By Farkas' Lemma (Lemma \ref{lem:farkas}, above), it suffices to show that if every nonnegative integer vector $x\in\ZZ^m_{\ge0}$ with $x^\intercal A = 0$ satisfies $x\cdot b\ge 0$, then also every real vector $x\in\RR^m_{\ge0}$ with $x^\intercal A = 0$ satisfies $x\cdot b\ge 0$.

    Toward this end, assume that the implication holds for integer vectors, and fix $x=(x_1,\cdots,x_m)\in\RR^m_{\ge0}$ with $x^\intercal A = 0$. The sketch of the proof is as follows. We would like to approximate $x$ by some nearby $q\in\QQ^m_{\ge0}$, apply the existing implication for integer vectors to $q$, and then pass back to $x$ in the limit. The problem is that if $q$ is an arbitrary rational vector close to $x$, there is no reason to expect the delicate equality $q^\intercal A = 0$ to still hold.

    To get around this difficulty, consider $\RR$ as a vector space over $\QQ$, and let $\beta_1,\cdots,\beta_k\in\RR$ be a basis for $\operatorname{span}\{x_i:i=1,\cdots,m\}$. That is, $\beta_1,\cdots,\beta_k$ are real numbers which are linearly independent over $\QQ$, such that any real number which can be written as a linear combination with rational coefficients of the $x_i$ can be written as a unique linear combination with rational coefficients of the $\beta_l$. For $i=1,\cdots,m$, let $x_i=x_i^1\beta_1+\cdots+x^k_i\beta_k$ denote the unique expression of $x_i$ as a $\QQ$-linear combination of the $\beta_l$. At this point, notice that if we write $A=(a_{i,j})$, then the $j$-th coordinate of the vector equality $0=x^\intercal A$ is
    \begin{align*}
        0=\sum_{i=1}^m x_i a_{i,j}
        =\sum_{i=1}^m \sum_{l=1}^k x_i^l\beta_l a_{i,j}
        =\sum_{l=1}^k\left(\sum_{i=1}^mx_i^l a_{i,j}\right)\beta_l.
    \end{align*}
    Because $A$ is an integer matrix, the above expresses zero as a $\QQ$-linear combination of the $\beta_l$. Because the $\beta_l$ are linearly independent, we conclude that $\sum_{i=1}^mx_i^l a_{i,j}=0$ for each $j=1,\cdots,n$ and $l=1,\cdots,k$. It follows that if we pick any $r_1,\cdots,r_k\in\QQ$ and set $q_i:=x^1_ir_1+\cdots+x^k_ir_k$, then $q_i$ is rational and the vector $q:=(q_1,\cdots,q_m)$ has the property that the $j$-th coordinate of $q^\intercal A$ is
    \begin{align*}
        (q^\intercal A)_j
        =\sum_{i=1}^m q_i a_{i,j}
        =\sum_{i=1}^m \sum_{l=1}^k x^l_i r_l a_{i,j}
        =\sum_{l=1}^k\left(\sum_{i=1}^mx_i^l a_{i,j}\right)r_l
        =0.
    \end{align*}
    Specifically, fix $\varepsilon>0$, and for each $l$ pick $r_l$ rational to be within $\varepsilon$ of $\beta_l$, with the further constraint that $q_i\ge0$. To see that this is always possible, we consider two cases. First, if $x_i=0$ then since the $\beta_l$ are linearly independent, it must be that $x^l_i=0$ for $l=1,\cdots,k$, and hence actually $q_i=0$ no matter what we pick for the $r_l$. Second, if $x_i>0$, then since the function $(y_1,\cdots,y_k)\mapsto x^1_iy_1+\cdots+x^k_iy_k$ is continuous and takes the value $x_i>0$ at the point $(\beta_1,\cdots,\beta_k)$, we conclude that $q_i=x^1_ir_1+\cdots+x^k_ir_k$ is strictly positive whenever the $r_l$ are sufficiently close to the $\beta_l$.

    The $q_i$ are non-negative rational numbers; let $N$ be a sufficiently large integer such that $Nq_i$ is a non-negative integer for all $i$. Then by above we have $q^\intercal A=0$ and hence $(Nq)^\intercal A=0$, so by assumption $(Nq)\cdot b\ge0$ and then dividing through by $N$ yields $ q\cdot b\ge 0$. But a little thought reveals that the function
    \begin{align*}
        (y_1,\cdots,y_k)
        &\mapsto (x^1_iy_1+\cdots+x^k_iy_k:i=1,\cdots,m)\cdot b\\
        &=\sum_{i=1}^m\sum_{l=1}^k x^l_iy_lb_i
    \end{align*}
    is continuous and takes the value $x\cdot b$ at $(\beta_1,\cdots,\beta_k)$. Therefore, it suffices to show that it is possible to find vectors arbitrarily close to $(\beta_1,\cdots,\beta_k)$ at which the function above is non-negative. But $\varepsilon>0$ was arbitrary and each $r_l$ was within $\varepsilon$ of $\beta_l$, so this is exactly what we have done.
\end{proof}

\bibliography{Stochastic_Environments}{}
\bibliographystyle{plain}

\end{document}